\documentclass[sigconf,10pt,nonacm]{acmart}
\usepackage{comment}
\usepackage{amsmath}
\usepackage{booktabs}
\usepackage{tabularx}
\usepackage{array}
\usepackage{xcolor}
\usepackage{listings}
\usepackage{xspace}
\usepackage{graphicx}
\usepackage{tikz}
\usepackage{dsfont}
\usepackage{enumitem}
\makeatletter\@namedef{ver@fixltx2e.sty}{2016/12/29 v2.1a fixes to LaTeX (obsolete)}\makeatother
\usepackage{dblfloatfix}
\usetikzlibrary{positioning,arrows.meta}

\newcommand{\sys}{\textcolor{black}{ALDIS}\xspace}

\begin{document}

\title{Think Outside the Blocks: Generating Custom End-to-End Transceiver Links}

\settopmatter{authorsperrow=3} %

\author{Priam Alataris}
\authornote{Equal Contribution. \newline
Emails: \{priam.alataris, anton.xue\}@austin.utexas.edu;
\{brandon.q.nguyen, kaushik, sanjay.shakkottai\}@utexas.edu;
sanghavi@mail.utexas.edu;
\{joshua.jurgensmeier, benjamin.peiffer\}@collins.com}
\affiliation{%
  \institution{University of Texas at Austin}
  \city{Austin}
  \state{Texas}
  \country{USA}
}

\author{Brandon Nguyen}
\authornotemark[1]
\affiliation{%
  \institution{University of Texas at Austin}
  \city{Austin}
  \state{Texas}
  \country{USA}
}

\author{Anton Xue}
\affiliation{%
  \institution{University of Texas at Austin}
  \city{Austin}
  \state{Texas}
  \country{USA}
}

\author{Joshua Jurgensmeier}
\affiliation{%
  \institution{Collins Aerospace}
  \city{Cedar Rapids} %
  \state{Iowa}
  \country{USA}
}

\author{Benjamin Peiffer}
\affiliation{%
  \institution{Collins Aerospace}
  \city{Cedar Rapids} %
  \state{Iowa}
  \country{USA}
}

\author{Kaushik Chowdhury}
\affiliation{%
  \institution{University of Texas at Austin}
  \city{Austin}
  \state{Texas}
  \country{USA}
}

\author{Sujay Sanghavi}
\affiliation{%
  \institution{University of Texas at Austin}
  \city{Austin}
  \state{Texas}
  \country{USA}
}

\author{Sanjay Shakkottai}
\affiliation{%
  \institution{University of Texas at Austin}
  \city{Austin}
  \state{Texas}
  \country{USA}
}

\renewcommand{\shortauthors}{Alataris \& Nguyen et al.}

\begin{abstract}

The combination of software-defined radios with recent advances in AI coding agents could enable wireless systems to autonomously design communication links that meet application requirements under diverse hardware and propagation conditions. We introduce \textbf{ALDIS}, an agentic system that synthesizes end-to-end transmitter--receiver pairs from natural-language requirements and adapts them to deployment conditions through simulation- and hardware-in-the-loop measurements. ALDIS generates GNU Radio code using a custom harness with wireless and deployment knowledge, memory from prior attempts, and a frontier model (Claude Opus 5.5), producing links that tolerate in-band interference, unsynchronized radios, and indoor fading. We ablate each component and compare the frontier model with an open-weight model (Nemotron 3.5 Bolt). Without ALDIS, direct prompting rarely yields radio code that meets user-specified objectives with the frontier model, and never with the open-weight model. We test ALDIS on multiple SDR platforms over laboratory links, links spanning hundreds of meters on NSF POWDER, and PROPSIM-emulated channels, and compare its waveforms against standards like 5G, 802.11p, LoRa, and NB-IoT, demonstrating the benefit of custom, scenario-specific waveforms. Finally, communications theory bounds the rate a channel can carry, which, compared with measurements, signals how far the current design is from optimal. Adding this signal to the feedback in the agentic loop narrows the difference between open-weight and frontier models, to our knowledge the first such result in any domain.
\end{abstract}


\maketitle
\section{Introduction}
\label{sec:introduction}

Sixth-generation (6G) wireless systems envision an \emph{AI-native} air interface that adapts to application requirements, deployment hardware, and propagation conditions~\cite{itu2023imt2030,hoydis2021ainative}.
Software-defined radios (SDRs) offer a foundation for realizing this vision: by implementing modulation, coding, synchronization, framing, and medium access in software, they turn much of wireless link design and reconfiguration into a problem of writing code~\cite{mitola1999cognitive}.
This shift is particularly timely given recent advances in large language model (LLM) coding agents, which can generate and modify programs from natural-language instructions~\cite{jimenez2024swebench}.
Together, these developments open up the possibility of radios that design entirely new wireless links from high-level natural-language requirements and autonomously redesign them as signal and interference conditions change.

\noindent $\bullet$ \textbf{Problem.} Realizing this vision of autonomous radio evolution requires more than generating executable radio code; software validity alone does not establish communication correctness.
For AI to design and redesign wireless links autonomously, it must also be able to verify that its generated designs satisfy user-specified requirements. The resulting wireless links must also operate reliably under real-world channel and hardware conditions~\cite{radiomaster2026}.
For instance, a GNU Radio flowgraph can compile and run without error while its receiver cannot decode anything intelligible because of timing errors, carrier-frequency offset, IQ imbalance, multipath, or interference~\cite{mohammadian2021rfimpairments}. Link reliability and performance depend jointly on the transmitter (TX) and receiver (RX) processing blocks, the unique characteristics of the propagation channel, uncontrolled factors like interference, and hardware impairments unique to the chosen radio platforms.
Thus, AI-generated code must not only ensure communication correctness but also have its performance evaluated against application requirements, measured through bit error rate (BER), goodput, occupied bandwidth, and other key performance indicators (KPIs), which can be supplied by the user in strict quantitative terms or expressed merely as a high level intent.

\noindent $\bullet$ \textbf{Limitations in state-of-the-art.} Recent work has begun exploring the use of LLM agents for wireless system design.
GRC-Agent~\cite{qoherent2026grcagent} and DeepRadio~\cite{lei2026deepradio} assist with flowgraph construction, debugging, and physical verification, but primarily support development workflows rather than the autonomous optimization of arbitrary end-to-end wireless links.
Other systems go further by using measured feedback to iteratively improve radio designs.
NVIDIA's AI Telco Engineer~\cite{aitoudia2026telco} optimizes individual communication algorithms through simulation, while RadioMaster~\cite{radiomaster2026} generates transmitters and validates them on physical hardware, but relies on fixed receivers and simulation-driven refinement. gr-autopilot~\cite{mazokha2026grautopilot} uses measurements from physical radios to refine GNU Radio flowgraphs. We study how measured feedback can guide changes to both ends of a link under user-specified constraints, including a switch from coherent QPSK to GFSK with a different receiver (Table~\ref{tab:refine}).%

\begin{figure}[t]
    \centering
    \includegraphics[width=0.9\linewidth]{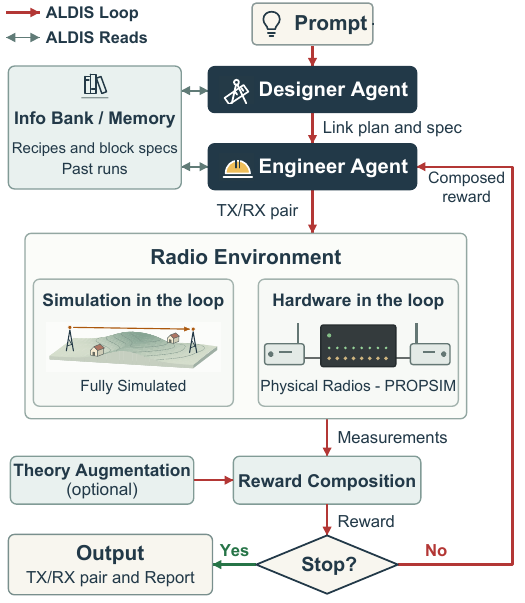}
    \Description{Block diagram of ALDIS. A prompt goes to the Designer agent and then to the Engineer agent, and both read the information bank and memory. The TX/RX pair from the Engineer is evaluated in simulation or on hardware, and a composed reward returns to the Engineer until a stopping criterion is met.}
    \caption{\sys overview. Using a shared information bank and memory, the Designer turns the user prompt into a link specification and plan, and the Engineer builds the Tx/Rx pair. A reward combining simulation or hardware measurements with a theory-based headroom estimate guides the Engineer's revisions. When a stopping criterion is met, \sys returns the selected pair and an evaluation report.}
    \label{fig:sys_overview}
\end{figure}

\noindent $\bullet$ \textbf{Our approach.} Our key observation is that %
wireless links themselves can serve as verifiers, even on physical hardware. Just as test suites and proof checkers provide verifiable feedback for coding and mathematics~\cite{lambert2024tulu3,novikov2025alphaevolve}, independently measured communication KPIs can guide the iterative refinement of wireless links. Agents can use these measurements to tune parameters, revise entire TX/RX architectures, or switch communication schemes to adapt their designs to real-world channel conditions and hardware impairments.

We present \textbf{\underline{A}}gentic \textbf{\underline{L}}ink \textbf{\underline{D}}esigner for \textbf{\underline{I}}mplementation on \textbf{\underline{S}}DRs, \sys, the first agentic system for open-ended, end-to-end PHY/MAC link design that autonomously generates and refines complete TX/RX pairs from natural-language specifications and physical deployment requirements (Figure~\ref{fig:sys_overview}).
In \sys, a \textit{designer agent} first proposes candidate architectures using an information bank of communications knowledge and persistent memory of earlier designs.
Then, the \textit{engineer agent} implements the corresponding GNU Radio TX/RX pairs and iteratively improves them based on measured performance and gap with the theory-predicted capacity feedback revising the underlying communication scheme.
To make this process both efficient and physically grounded, \sys combines two tiers of verification: a lightweight GNU Radio simulation loop for rapid exploration under modeled channel and hardware impairments, and a hardware-in-the-loop path through physical SDRs and a channel emulator.
Both tiers feed measurements into the same design loop, allowing agents to refine complete wireless links based on simulated and real-world performance.

\noindent\textbf{Our contributions are as follows:}
\begin{enumerate}[topsep=4pt, partopsep=0pt, itemsep=2pt, parsep=0pt]
    \item We introduce a framework for autonomous, verifiable, closed-loop design of wireless links, in which measured communication performance guides the iterative refinement of end-to-end PHY/MAC TX/RX pairs. Moreover, we show how this feedback can steer agents toward different communication schemes, while persistent memory improves design quality and efficiency across successive runs (\S\ref{sec:overview}).

    \item We develop \sys, a model-agnostic agentic system that realizes this framework through natural-language-driven code generation and a two-tier verification stack, enabling rapid exploration in simulation and refinement through physical SDR measurements (\S\ref{sec:sitl}, \S\ref{sec:hitl}).

        \item We demonstrate how communications theory can add a further signal to an agentic loop by providing capacity limits and other performance bounds. We do this by using the gap between current performance and the theoretical Shannon limit to explicitly change the reward function the model optimizes for at each iteration of radio code generation (\S\ref{subsec:theory-aug-reward}). Our results on both an AWGN channel and a fading channel (Appendix~\ref{app:theory-d7}) show that this improves the final performance when the LLM used is the (smaller, open weights) Nemotron model, while having no particular effect when the LLM is Claude Opus 5.5 (a frontier closed model). Theoretical bounds have appeared before in LLM-driven search, where they normalize the score of candidate heuristics for combinatorial problems such as bin packing~\cite{liu2024eoh,yao2025meoh}. In our work, the bound plays a different role and changes what the agent optimizes. Instead of stopping once the requirements are met, ALDIS pushes the design toward capacity. To the best of our knowledge, ours is the first result, in any domain, showing that putting a theoretical bound explicitly in the reward of an agentic loop narrows the gap between an open-weight model and a closed frontier model.

    \item We evaluate \sys across frontier (Claude Opus~5.5~\cite{anthropic2026opus55}) and open-weight models (Nemotron~3.5 Bolt~\cite{nvidia2026nemotronbolt}), in simulation, hardware-in-the-loop emulation with SDRs and channel emulators, as well as on the NSF POWDER platform ~\cite{breen2021powder} spanning links over hundreds of meters, demonstrating substantial improvements in link feasibility (30\% to 97\% for a frontier model), feedback-driven design refinement, and success in difficult OTA deployments (\S\ref{sec:results}, \S\ref{sec:livedemo}).
    
    \item We will open-source the raw \sys harness for the community to replicate and accelerate the field of autonomous wireless AI systems. 
\end{enumerate}

\section{Related Work}
\label{sec:related-work}

\textbf{Coding agents and verifiable feedback.}
Large Language Models (LLMs) that combine reasoning with tool use~\cite{yao2023react} can act as capable problem solvers, and coding agents such as Claude Code~\cite{anthropic_claude_code}, OpenAI Codex~\cite{openai_codex}, and Gemini CLI~\cite{google_gemini} have developed remarkable performance quickly~\cite{jimenez2024swebench, merrill2026terminalbench, jain2025livecodebench}. Where actions can be directly measured, reinforcement learning with verifiable rewards (RLVR) can accelerate this improvement~\cite{lambert2024tulu3}. Wireless link KPIs are objectives of this kind and, in our setting, \sys uses these signals at inference.

\textbf{Agents for wireless systems.}
Language-model assistants for GNU Radio Companion (GRC)~\cite{gnuradio} support flowgraph creation, debugging, and validation~\cite{qoherent2026grcagent, lei2026deepradio}, and flowgraphs and GRC blocks have served as the backbone of larger agentic and time-sensitive systems~\cite{bryant2026agentic, david2025cognitive}. Yet these solutions fail to validate outputs on downstream key performance indicators, which the wireless domain demands~\cite{baur2025evaluation}. Agents for algorithm discovery~\cite{aitoudia2026telco}, spectrum sensing~\cite{zhang2026rfagent}, and radio-map generation~\cite{quan2025radiomap} show that tool-calling agents can enhance wireless use cases, but each serves a small role within a large communication system. RadioMaster~\cite{radiomaster2026} and the concurrent gr-autopilot~\cite{mazokha2026grautopilot} come closest to our objectives (\S\ref{sec:introduction}); however, both build only the transmit chain against a fixed (hardware) receiver, ignoring receiver-side design choices including timing, estimation, and correction, and gr-autopilot currently does not present any quantitative results. \sys instead searches over the receiver together with the transmitter, in simulation and on hardware, and scores the pair on the user's own requirements. \sys also places communications theory inside the loop. On an AWGN link, adding the gap to Shannon capacity to the reward raises the open-weight model's median goodput from 31\% to 37\% of capacity, and brings its best design within three percentage points of the frontier model's median (\S\ref{subsec:theory-aug-reward}). The gain carries over to a fading channel (Appendix~\ref{app:theory-d7}).

\textbf{Cognitive radio, AI-native physical layers, and simulators.}
Cognitive radio envisions radios that adapt to users and environments~\cite{mitola1999cognitive}. While 5G LDPC codes already operate within 1~dB of the constrained capacity of their QAM constellations~\cite{andrews2024takes}, next-generation standards could let AI design air interfaces for specific hardware and deployments~\cite{hoydis2021ainative}. NVIDIA Sionna~\cite{hoydis2022sionna} supports link simulation and differentiable ray tracing, while NSF PAWR testbeds such as COSMOS, AERPAW, and POWDER support rapid prototyping and over-the-air validation~\cite{raychaudhuri2020cosmos,marojevic2020aerpaw,breen2021powder}. Integrating a full radio code generation harness with these simulators and test platforms can be transformative for the community. Appendix~\ref{app:related-work} discusses related work in more detail.

\section{\sys System Overview}
\label{sec:overview}

Transforming user intent into a custom full-link radio configuration requires more than generating an implementation from a natural-language prompt, often requiring expert-level domain and AI knowledge to structure such a prompt~\cite{zamfirescu2023johnny}. For example, in programming, beginners have difficulty expressing and revising requests even for tasks within their coding ability~\cite{nguyen2024misread}. Similarly, even when the request is clear, high-level objectives are far from lower, block-level implementation. Many combinations of GNU Radio blocks are semantically similar but have different properties, and how these blocks interact in a transmit/receive chain is non-trivial. A system must put the right blocks together, connect them in a syntactically correct manner, and refine the resulting link without compounding errors across iterations.

These requirements motivate \sys, a multi-agent system that builds a custom link from minimal communication requirements, vague scene descriptions, and deployment hardware information. The \textit{Designer} turns the user's request into a link plan, and the \textit{Engineer} builds the transmitter and receiver from that plan and refines them using measurements from the radio environment (Figure~\ref{fig:sys_overview}). Shared memory lets both subsystems learn from previous mistakes in later runs (\S\ref{sec:infobank}). A user can thus describe the desired application and constraints while leaving the scheme unspecified, without selecting a modulation or supplying prior examples for few-shot prompting. Most importantly, \sys's intermediate outputs keep user interpretability at the system's core. We discuss each of these component blocks below.

\subsection{The Designer}

The first stage of ALDIS is the Designer agent, which serves three key purposes. First, it must translate potentially vague descriptions of communication requirements and deployment conditions into a standardized link specification within ALDIS that remains interpretable to the user. Second, it must use its knowledge of wireless systems to propose an initial TX/RX architecture to warm-start the Engineer. Finally, it must learn from previous runs of ALDIS, building on successful designs and avoiding past mistakes to improve both design quality and generation efficiency. We next describe how the Designer accomplishes each of these tasks.

\subsubsection{Interpreting User Intent}
\label{sec:intake}
\begin{figure}[t]
  \centering
  \resizebox{\columnwidth}{!}{%
    \begin{tikzpicture}[
      x=1mm, y=1mm,
      every node/.style={inner sep=0pt, outer sep=0pt},
      panel/.style={
        draw=black!75, rounded corners=1pt, line width=.45pt
      },
      head/.style={
        anchor=west,
        font=\sffamily\bfseries\fontsize{8}{9}\selectfont
      },
      body/.style={
        anchor=north west, align=left,
        font=\rmfamily\fontsize{7.5}{8.7}\selectfont
      },
      flow/.style={->, >=stealth, line width=.5pt}
    ]

      \draw[panel] (0,6) rectangle (41,30);
      \draw[panel] (45,6) rectangle (86,30);
      \node[head] at (2,27.3) {Text prompt};
      \node[head] at (47,27.3) {Whiteboard image};

      \node[body,text width=37mm] at (2,24.5) {%
        Two B210s, each on its own oscillator. 2.4 GHz, 5 MS/s.
        At most 1 MHz (99\% occupied), at least 100 kb/s,
        BER at most $10^{-3}$, and $|\mathrm{mean}(x)|$ at least 0.5.};

      \node[anchor=north] at (65.5,24.5) {%
        \includegraphics[width=39mm,height=17mm,keepaspectratio]
          {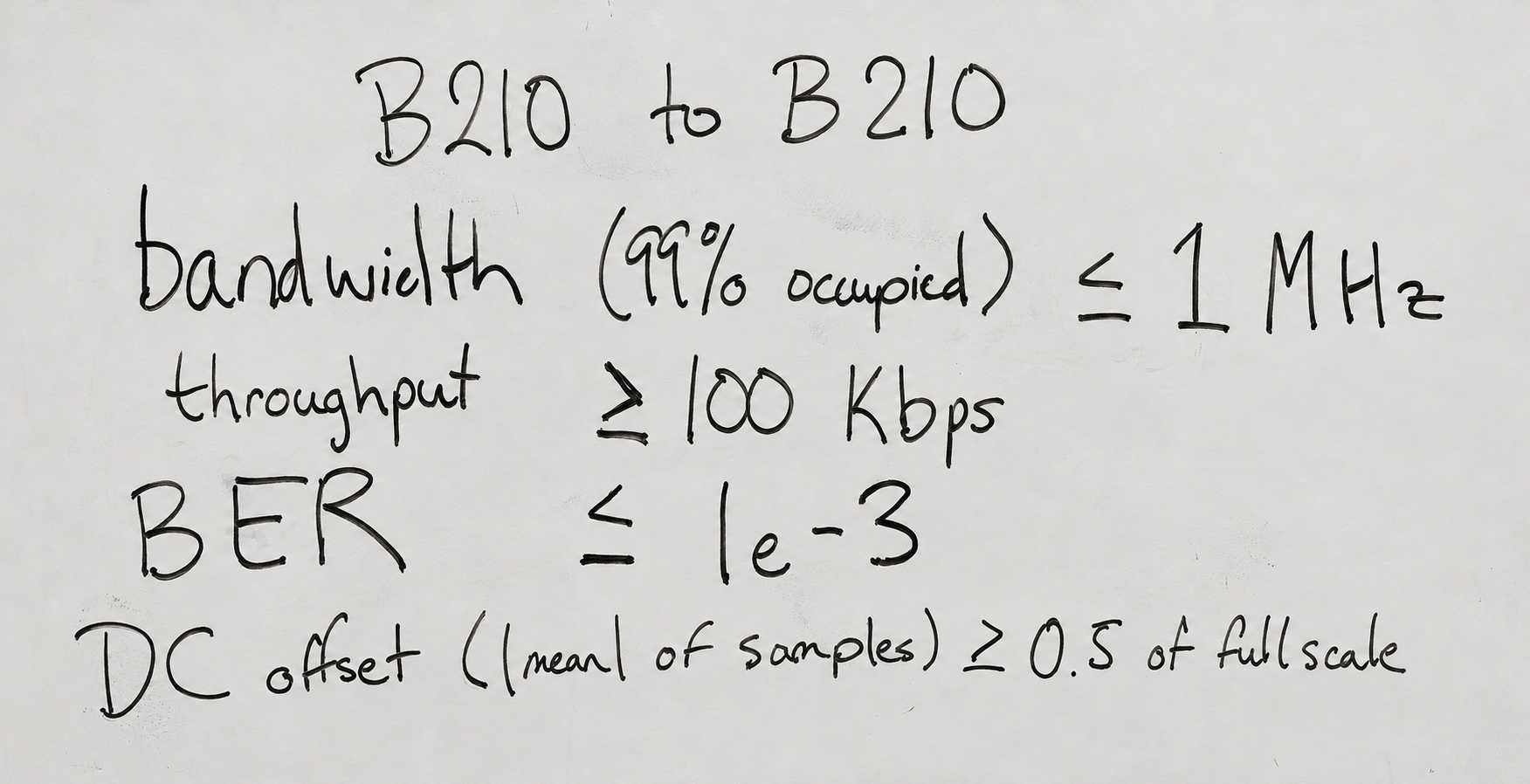}};

      \draw (20.5,6) -- (20.5,4) -- (65.5,4) -- (65.5,6);
      \draw[flow] (43,4) -- (43,2);

      \draw[panel] (0,2) rectangle (86,-13);
      \node[head] at (2,-0.7) {Intake};
      \node[body,anchor=east] at (84,-0.7) {\texttt{spec.json}};
      \draw[black!35] (2,-2.8) -- (84,-2.8);

      \node[body] at (2,-3.8) {%
        99\% occupied BW $\leq 1$ MHz\\
        Throughput $\geq 100$ kb/s\\
        BER $\leq 10^{-3}$};

      \node[body] at (45,-3.8) {%
        $|\mathrm{mean}(x)| \geq 0.5$\\
        B210 $\to$ B210, free-running\\
        2.4 GHz carrier, 5 MS/s};

      \draw[flow] (25,-13) -- (25,-16);

      \draw[panel] (0,-16) rectangle (50,-34);
      \node[head] at (2,-18.7) {Plan for the Engineer};
      \node[body,text width=46mm] at (2,-21.5) {%
        Check Shannon feasibility and match channel and hardware profiles.
        Select a TX/RX recipe, link parameters, two fallbacks,
        and parameter sweeps.};

      \draw[panel] (56,-16) rectangle (86,-34);
      \node[head] at (58,-18.7) {Information bank};
      \node[body] at (58,-21.5) {%
        Design rules, recipes\\
        Channel taps\\
        Radio profiles\\
        Block library};

      \draw[flow] (56,-25) -- (50,-25);
    \end{tikzpicture}%
  }

  \Description{Diagram in which a text prompt and a whiteboard image are converted by intake into the same specification, followed by a plan for the Engineer that draws on the information bank.}
  \caption{\sys{} converts text and whiteboard prompts into the same link
    specification. The Designer uses it with the information bank to
    prepare an initial link plan for the Engineer.}
  \label{fig:prompt-image-spec}
  \vspace{-10pt}
\end{figure}

Before making any design decisions, the Designer makes its 
interpretation of the user's request explicit through a 
standardized link specification (\texttt{spec.json}),
handling diverse inputs from natural language text, screenshots, mathematical reward functions, and pseudocode (Figure~\ref{fig:prompt-image-spec}). The intake is responsible for setting hard constraints, saving a scene description, and defining a deployment profile. Downstream tasks will use these to initialize the SITL transmission environment and to evaluate candidate TX/RX performance. The resulting \texttt{spec.json} also serves as a debugging tool, allowing the user to review how the request was understood before any decisions were made.

\subsubsection{From Specification to Architecture}
\label{sec:planner}

Given the link specification, the Designer 
draws on the information bank and system memory to formulate 
an initial TX/RX architecture for the Engineer.
Before investigating further, the designer also examines the constraints for basic Shannon capacity feasibility. Additionally, two matching algorithms select the most representative channel and hardware profile, and pre-configure the evaluation pipeline. If a feasible solution exists, the agent selects modulation, symbol rate, pulse shaping, coding and framing, and the overall RX synchronization chain as design choices. Moreover, the designer calls on the information bank and memory more than any other agent. 

The plan names a primary design, specifying a starting recipe, the link parameters, structural changes, the expected metrics, and a rationale. Two alternative candidates are also suggested, forming a queue in case a candidate continues to fail or underperform; finally, the designer suggests parameter sweeps for evaluation.

\begin{table}[b]
  \centering
  \footnotesize
  \caption{The Information Bank equips \sys with the resources for diverse generation; repeated use of \sys populates the memory bank.}
  \label{tab:infobank}
  \begin{tabularx}{\columnwidth}{@{}>{\raggedright\arraybackslash}p{1.5cm}>{\raggedright\arraybackslash}X@{}}
    \toprule
    Part & Contents \\
    \midrule
    Design rules  & 8 guides on TX/RX, hardware, scenes, radar, and more \\
    Recipes       & 31 TX recipes (22 with matched RX), 8 radar recipes \\
    Channel bank  & 180 presets in 27 families, including 3GPP TDL/CDL/NTN,
                    IEEE~802.11, HF, and underwater channels \\
    Hardware bank & 51 profiles covering 50 radio pairs built from 23 radio
                    models and one ideal pair \\
    Block catalog & 579 GNU Radio 3.10.12 blocks with parameters, ports,
                    and stream types for each block \\
    \midrule
    Memory        & run ledger, lessons, agent-built tools \\
    \bottomrule
  \end{tabularx}
\end{table}

\subsubsection{Domain Knowledge and Memory}
\label{sec:infobank}
The Designer draws on two complementary resources to inform 
its design decisions: an information bank of curated wireless 
systems knowledge and persistent memory of previous runs of \sys.
The bank is read-only during a run and comprises five parts as depicted in Table~\ref{tab:infobank}. \textit{Design rules} describe what a working TX/RX chain requires, including the deliverable interface, receiver synchronization techniques, and channel or hardware impairments compensation. \textit{Recipes} provide verified link templates from which the Designer selects, the builder realizes, and the evaluator suggests changes for. It is important to note that an initial recipe selection does not restrict subsequent iterations to that family of TX/RX pairs (\S\ref{sec:planner}).

As channels, radios, and the block library grow, the more \sys's internal evaluation pipeline can model, further motivating a hardware-in-the-loop capacity. Current channel taps and radio profiles are curated from wireless standards %
and directly from data sheets; however \sys can accommodate custom impulse responses or radio characteristics. 

\subsection{The Engineer}
\label{sec:engineer}

Given the plan from the Designer, the Engineer must build a working TX/RX pair and iteratively refine it to meet the user's objectives. First, it must be able to reliably evaluate candidate links under representative channel and hardware conditions. Second, its evaluation environment must be sufficiently expressive to accommodate complex deployment scenarios, including interferers and eavesdroppers. Third, it must translate the measured link performance into a reward that captures potentially competing user objectives. Finally, it must reason about these measurements to identify shortcomings in the current design and determine whether to tune individual parameters, make structural changes, or adopt an entirely different communication scheme. These considerations motivate our measurement-driven actor-critic architecture, which we describe next.

\subsubsection{Simulation-in-the-Loop (SITL)}
\label{sec:sitl}
\begin{figure}[t]
    \centering
    \includegraphics[width=\linewidth]{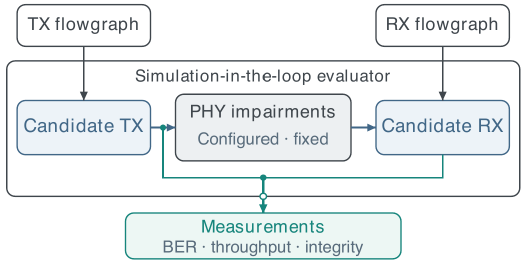}
    \Description{Block diagram of the simulation-in-the-loop evaluator. The candidate transmitter feeds a fixed PHY impairment stage and then the candidate receiver, and measurements of BER, throughput and integrity are returned.}
    \caption{\sys provides a software simulation-in-the-Loop evaluator to optimize the TX/RX link and provide deterministic measurements for iterative improvement. PHY impairments include channel modeling and radio impairments.}
    \label{fig:sitl}
\end{figure}

To establish communication correctness, \sys evaluates each candidate pair in a simulated radio environment.
The harness runs the transmitter to a capture, measures transmit metrics on the stream that would reach the radio's digital-to-analog converter, and writes the impaired samples to a file that the receiver reads in isolation (Figure~\ref{fig:sitl}). Across TX and RX, SITL models radio-specific I/Q imbalance, LO leakage, quantization, and carrier frequency or clock offset. If the user does not specify an environment, \sys assumes a standard AWGN channel. Otherwise, \sys emulates block fading for the chosen scene, giving each segment of 32{,}768 samples an independent channel realization with delays, fading phases, and Doppler shifts drawn from the scene preset. Runs continue until at least 192 fading states have been observed, and the same receiver decodes an AWGN-only reference to separate channel losses from implementation losses.

To keep candidates from gaming the rewards, SITL derives each message from the candidate's hash and makes it longer than any simulated transmission, so the data change with each candidate and do not repeat within a transmission. SITL also deletes the payload file from the RX directory before the receiver runs. Together, these safeguards prevent candidates from hard-coding messages or reading the payload directly. SITL checks the receiver's output against the transmitted bits for undelivered bits, then retests the receiver with noise alone to confirm a null or chance-level output. A failed integrity check invalidates the evaluation and leaves BER unmeasured. For candidates that pass, SITL reports the median over 5--8 transmissions of $2^{20}$ samples each.

\begin{table*}[t]
\centering
\footnotesize
\caption{Two refinement traces of the same prompt (D7: 3.5~GHz, 5~MS/s, static indoor office), both scored on \texttt{wlan-tgn-d-los-2g4} channel through a free-running TX/RX pair. \sys encourages iterative refinement towards user objectives, maximizing reward. Top model: Claude Opus~5.5. Bottom model: Nemotron~3.5~Bolt.}
\label{tab:refine}
\begin{tabularx}{\textwidth}{@{}l>{\raggedright\arraybackslash}p{5.2cm}>{\raggedright\arraybackslash}Xll@{}}
\toprule
Action & Diagnosis & Change to the TX/RX pair & BER & Reward \\
\midrule
(plan) & -- & framed coherent QPSK, 2.5~MBd, 48-symbol preamble & $1.03\times10^{-2}$ & 0 (1/2 met) \\
\texttt{FIX} & preamble threshold not normalised to the fade & RX: symbol AGC before the correlator; Costas $0.020\rightarrow0.005$ & $2.88\times10^{-2}$ & 0 \\
\texttt{TUNE} & Costas too wide at this rate & TX/RX: $2.5\rightarrow1.667$~MBd; RX Costas $0.005\rightarrow0.0025$ & $3.34\times10^{-3}$ & 6.82 \\
\texttt{TUNE} & spend the BER margin on rate & TX/RX: $1.667\rightarrow2.5$~MBd, payload $976\rightarrow720$; Costas $0.001$ & $1.48\times10^{-2}$ & 0 \\
\texttt{FIX} & integer 2 samples/symbol sits on a thin ridge & TX/RX: 2.0~MBd ($5/2$ resampler); RX Costas $0.0015$ & $4.34\times10^{-3}$ & {\textbf{7.88}} \\
\midrule
(plan) & -- & framed coherent QPSK, 3.85~MBd, preamble threshold 0.5 & $0.054$ & 0 (1/2 met) \\
\texttt{TUNE} & missed preambles in the fades & RX: preamble threshold $0.5\rightarrow0.15$; Costas $0.020\rightarrow0.030$ & $0.50$ & 0 (0/2 met) \\
\texttt{REMAKE} & coherent framing erased by the fades & continuous differential QPSK, 2.5~MBd, Costas $0.030$ & $0.109$ & 0 \\
\texttt{REMAKE} & Costas cannot acquire the $\pm3.5$~kHz offset & GFSK $h{=}0.5$, BT$\,{=}\,0.35$, 4 samples/symbol; discriminator slicer & $5.38\times10^{-3}$ & {\textbf{2.84}} \\
\bottomrule
\end{tabularx}
\end{table*}

\subsubsection{Interference and Eavesdropping}
\label{sec:interferencesim}
User requirements may extend to include resilience to interference and covertness against eavesdroppers (Eves).
Intake records each interferer as a tone or noise band with a carrier offset and power in dBFS or relative to the signal. The harness adds interferers with noise after the channel so both pass through the intended receiver's hardware chain. Eve knows the design except for declared secrets and listens through its own channel and radio, with the specified path loss and without the interferers. We fit detection thresholds to noise-only windows and count a transmission as \textit{undetected} if the detectors fire in only a small fraction of captures, and as \textit{undecoded} if neither Eve's receiver with arbitrary keys nor a reference receiver recovers the payload.

\begin{table}[b]
\centering
\footnotesize
\caption{\sys SITL metrics}
\label{tab:metrics}
\begingroup
\setlength{\tabcolsep}{3pt}
\renewcommand{\arraystretch}{0.95}
\begin{tabularx}{\columnwidth}{@{}l>{\raggedright\arraybackslash}Xl@{}}
\toprule
Source & Metric & Unit \\
\midrule
TX Welch PSD & BW (99\%, 90\%, $-26$, $-3$~dB) & Hz \\
TX samples   & Power and peak & dBFS \\
             & PAPR, DC offset & dB, FS \\
Payload runs & Raw bit rate $R_b$, median RX BER & b/s, -- \\
Derived      & BER-adjusted rate $G$, spec. efficiency $G/B$ & b/s, b/s/Hz \\
Link budget  & $E_b/N_0$, in-band SNR & dB \\
Audio        & Audio SNR & dB \\
Radar        & Peak sidelobe, resolution & dB, m \\
Protocol     & Frames, payload fraction & -- \\
Eavesdropper & Detection, decoding & -- \\
\bottomrule
\end{tabularx}
\par\smallskip
\endgroup
\end{table}

\subsubsection{Rewarding Link Performance}
\label{sec:rewards}
The Engineer requires a reward that distinguishes feasible 
from infeasible designs while encouraging improvements beyond 
the minimum user requirements.
Transmission metrics (Table ~\ref{tab:metrics}) are measured at the TX output stream, and link metrics come from the candidate's own receiver. Any metric accepts any comparison or a goal alone, and a requirement that matches no predefined metric can be written as an expression over them. For constraint $i$ on metric $x_i$ with threshold $T_i$, \sys computes a normalized margin $m_i$ that is positive when the constraint is satisfied:
\begin{equation}
\label{eq:margin}
m_i = \sigma_i\,\frac{x_i - T_i}{s_i}, \qquad \sigma_i \in \{+1,-1\}
\end{equation}
where \(s_i = |T_i|\), or a fixed natural scale of the metric when \(T_i = 0\) (e.g., the sample rate for bit rates, \(10\) for decibel metrics). \sys uses a default linear reward defined by:
\begin{equation}
\label{eq:reward}
R = \mathds{1}\Big\{\min_i m_i \ge 0\Big\}\Big(1 + \sum_i w_i\, m_i\Big)
\end{equation}
where only feasible solutions, filtered by the indicator function, receive a nonzero value. Simply meeting the prompt corresponds to $R \ge 1$, and margins measure how much better a design exceeds it. Note that only constraints expressed within the user input are weighted towards the SITL reward. The weights $w_i$ are uniform by default, but can be set independently to motivate different behavior, as seen in Figure ~\ref{fig:weighted-reward}.

\subsubsection{Measurement-Driven Refinement}
After reviewing candidate validity and overall link performance, and trends against the best candidate so far, \sys makes a judgment on the design quality of the builder and suggests improvements. Before committing to a change, it may also sweep link variables and re-simulate the candidates to see each sweep's "gradient" on SITL measurements. An evaluator then names exactly one action:
\begin{itemize}
\item \textbf{\texttt{TUNE}}: alter parameter values, used when a sweep shows a robust gain of at least 1\%.
\item \textbf{\texttt{FIX}}: change candidate structure (add, remove, or replace blocks), used when a structural limitation caps the reward.
\item \textbf{\texttt{REMAKE}}: move to the plan's next alternative, or completely new TX/RX design, used when the scheme family itself is the limit or multiple fixes have failed.
\end{itemize}
Finally, each iteration ends with a \texttt{CONTINUE} or \texttt{STOP} verdict that must cite evidence from its turn for interpretability.

Table~\ref{tab:refine} shows two examples of refinement traces in the \sys system using a frontier and open-weight model. In both, the Evaluator diagnoses each failure from the measured KPIs and chooses between parameter and structural changes accordingly: Claude rescues a failing coherent QPSK design with \texttt{FIX} and \texttt{TUNE} steps, and recovers when one rate push breaks feasibility, while Nemotron abandons coherent QPSK through two \texttt{REMAKE}s and lands on a feasible, yet completely different, GFSK scheme.

\textbf{When to stop?} A run stops when the Evaluator's \texttt{STOP} verdict is accepted after at least two iterations with a programmable maximum iteration limit. Otherwise \sys finishes when the best reward has improved by less than 1\% over three consecutive iterations after a feasible candidate exists in the case that many previous iterations were unsuccessful. In our experiments, each attempt was additionally capped at 8~h and \$60 of model usage (if using a frontier model) to limit resource expenditure. A run that finds no feasible design still returns its best candidate together with an infeasibility explanation.

\begin{figure*}[b]
\centering
\includegraphics[width=\textwidth]{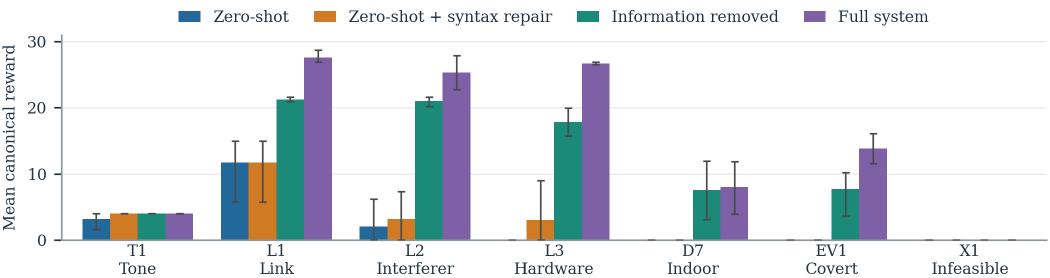}
\Description{Bar chart of mean canonical reward for seven prompts under four conditions: zero-shot, zero-shot with syntax repair, information removed, and the full system.}
\caption{\sys outperforms both zero-shot baselines on non-trivial link tasks that include scenes, hardware, or scenario-specific interferers/eavesdroppers. Note that X1 is infeasible and is meant as a sanity check.}
\label{fig:versions}
\end{figure*}

\subsection{\sys Behavioral Analysis} 
\label{sec:results}

Evaluation considers eight prompts, each chosen to exercise a different part of the design problem (see Appendix~\ref{app:prompts}). 

\begin{enumerate}[labelindent=\parindent, leftmargin=*, align=left, labelwidth=!, style=unboxed]
\item[\textbf{T1)}] A trivial zero-data tone base case
\item[\textbf{L1--L3)}] A basic communication goal, then with an interferer, and then with specific radios
\item[\textbf{D7)}] Realistic indoor communication with a channel instead of AWGN
\item[\textbf{EV1)}] Tests covertness against a passive eavesdropper
\item[\textbf{X1)}] An intentionally infeasible goal where we expect infeasibility
\item[\textbf{W)}] Four constraints that each suggest a different scheme if reward is weighted differently
\end{enumerate}

\textbf{Models and conditions.} We consider a frontier model in Claude Opus~5.5, and in some ablations, an open-weight model in NVIDIA's Nemotron~3.5~Bolt~74B-A9B (quantized to FP8) \cite{nvidia2026nemotronbolt}. Unless noted otherwise, every collected run starts with empty memory.

\textbf{Scoring.} After generation, each run is re-evaluated on its prompt's reference gold specification which includes a channel and radio type, removing \sys's interpretation of prompt variables from evaluation. We refer to this as the \emph{canonical} score. A design is \emph{feasible} if it meets every constraint and passes every integrity gate; an otherwise \emph{infeasible} design scores zero. 

\begin{table}[t]
\centering
\small
\caption{Flowgraph feasibility shows how frontier and open-weight models depend on the information bank and \sys harness. \sys generates feasible (passing user constraints) flowgraphs for both model types, increasing capability beyond native support.}
\label{tab:harness_information}
\setlength{\tabcolsep}{3pt}
\begin{tabularx}{\columnwidth}{@{}l>{\raggedright\arraybackslash}Xrrr@{}}
\toprule
Model & Condition & Feasible & Rate & Cost (\$) \\
\midrule
\multicolumn{5}{@{}l}{\textbf{A. Zero-shot vs.\ Information bank removed vs.\ Full system}} \\
Claude & Zero-shot & 9/30 & 30.0\% & 0.68 \\
Claude & Zero-shot + repair & 12/30 & 40.0\% & 0.68 \\
Bolt & Zero-shot & 0/30 & 0.0\% & --- \\
\midrule
Claude & Information removed & 28/30 & 93.3\% & 9.95 \\
Bolt & Information removed & 6/30 & 20.0\% & --- \\
\midrule
\multicolumn{4}{@{}l}{\textbf{B. Mean reward of feasible runs}} & \textbf{Reward} \\
\textbf{Claude} & \textbf{Full system} & \multicolumn{3}{r@{}}{\textbf{17.8}} \\
Bolt & Full system & \multicolumn{3}{r@{}}{8.4} \\
\bottomrule
\end{tabularx}
\end{table}

\subsubsection{\textbf{Even a Frontier Model Needs \sys, and Open-Weight models rely far more on Information Banks}}
\label{sec:harness-infobank-ablation}

We ran prompts T1-X1 repeatedly across both Open and Closed models to sweep a broad range of scenarios, and ablated across two axes: 1) the \sys harness itself, and 2) the Information Bank. Table~\ref{tab:harness_information} reports feasibility, and Figure~\ref{fig:versions} reports the canonical reward of the delivered designs.

\textbf{The \sys harness raises Claude's feasibility from 30\% to 96.7\% and Bolt's from 0\% to 83.3\% of eligible runs.} A single Claude call produces a feasible pair in 9 of 30 attempts (Table~\ref{tab:harness_information}A), and syntax repair recovers only three more. A majority of zero-shot failures are beyond formatting errors but rather due to designs that do not meet the given constraints, which further validates this gap between software validity and communication correctness. 

Moreover, a frontier model can only produce a satisfactory output on easier AWGN-like links: L1 in 4/5 attempts and L2 in 1/5. When prompted to fit a specific radio, deal with a specific channel, or a mid-band interference, a standalone model struggles to produce a feasible output. The harness, however, raises the average cost per run from \$0.68 to \$10.80, but that cost buys the jump in feasibility from 30\% to 97\% and the capacity to service more difficult use cases. This is a cost worth paying as Figure~\ref{fig:versions} demonstrates. 

For a frontier model such as Claude, removing the information bank barely changes whether a feasible design is found (28/30 versus 29/30), but it lowers the quality of the designs it finds. The mean canonical reward falls by 17--45\% on four of the five design tasks, as the model tends to settle on lower-order constellations (Figure~\ref{fig:versions}). The information bank thus adds depth rather than breadth. On the other hand, Nemotron Bolt never produced a single feasible zero-shot design, making its improved performance with \sys notable; however, unlike its frontier counterpart, removing information support from an open-weight model is crippling.  Bolt's 25/30 performance with the bank plummets to 6/30 without, highlighting a stronger dependence on curated knowledge on top of the \sys system itself. 

\begin{figure}[b]
\centering
\includegraphics[width=\columnwidth]{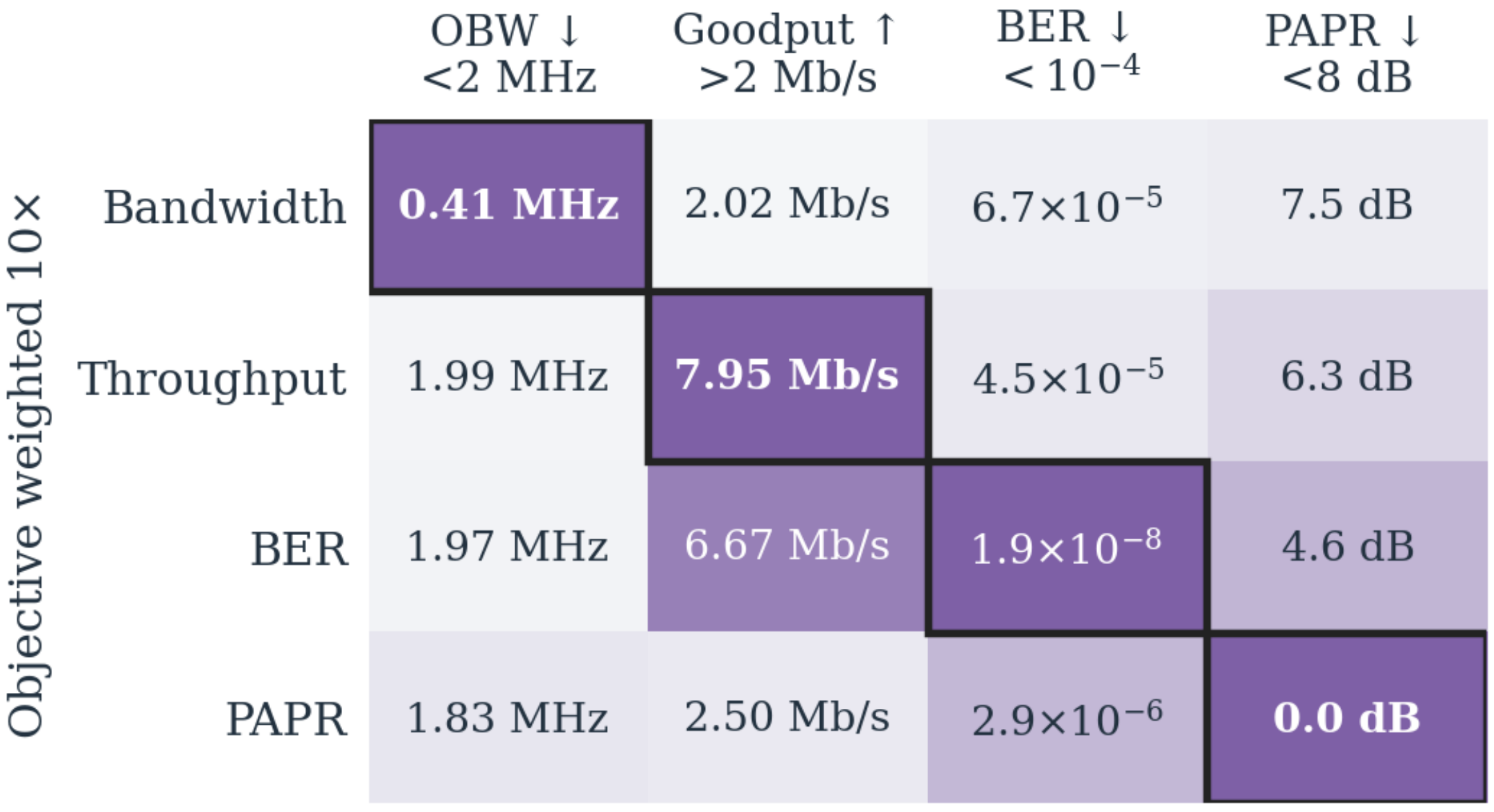}
\Description{Four-by-four matrix of the occupied bandwidth, goodput, BER and PAPR achieved when each of the four objectives is weighted ten times more than the others.}
\caption{\sys supports nonuniform reward weighting. By choosing which reward to weigh heaviest (rows), \sys achieves significantly different outcomes while meeting the minimum objective set (columns).}
\label{fig:weighted-reward}
\vspace{-7pt}
\end{figure}

\subsubsection{\textbf{Steering Designs with Reward Weights Representative of Resource Scarcity}}
\label{sec:results-weights}

Prompt W (Appendix~\ref{app:prompts-rewards}) was written with four constraints and margins on comparable scales: occupied bandwidth below 2~MHz, goodput above 2~Mb/s, BER below $10^{-4}$, and PAPR below 8~dB. In this situation, which resource(s) are most valuable can highly influence the optimal scheme. For example, a constant-envelope GMSK design is better if PAPR is prioritized, since it eliminates envelope variation. However, this comes at the cost of rate, whereas a wideband 16-QAM design triples the rate, and the same constellation at a slower symbol rate fits in a third of the bandwidth. \textbf{\sys's Actor-Critic nature can find high-scoring schemes in nonuniform reward regimes (Eq.~\ref{eq:reward}).}

We weight different resources (bandwidth, rate, error, envelope) ten times as much as the others, and compare output metrics in a confusion-style matrix (Figure~\ref{fig:weighted-reward}) to both confirm that each design wins on its prioritized resource and expose the trade-offs it makes elsewhere.

\textbf{Reweighting the reward steers \sys along the classic physical-layer trade-offs.} In Figure~\ref{fig:weighted-reward}, each arm delivers the best design for the resource its specific reward prioritizes, and the margins that degrade follow textbook trade-offs. The bandwidth arm fits its link into 0.41~MHz, less than 25\% of the spectrum of other generations but carries less than a third of the throughput. Furthermore, the constant-envelope FSK simultaneously sacrifices most of its rate optimizing for PAPR (Figure~\ref{fig:weighted-reward}). Finally, BER weight lowers error rate by more than three orders of magnitude but at a cost of only 16\% of its rate and a non-constant envelope. Although all designs meet equal overarching constraints, scheme decisions are steered by the reward weights alone, and the resulting designs follow the trade-offs that communication theory predicts.

\subsubsection{\textbf{Memory caching offers both performance and efficiency gains}}
\label{sec:results-memory}

Memory equips subsequent runs with lessons and decisions from prior designs, including rewards and evaluations. To this extent, we examine \sys in two ways. First, we examine the high-level impacts of memory in \sys: all generations in \S\ref{sec:harness-infobank-ablation} and \S\ref{sec:results-weights} wiped memory between runs for consistency, but we want to quantify and analyze the impact of increasing the information available to the system. Second, sequential runs that generate the same prompt back-to-back, starting with empty memory and repeatedly caching old attempts, can highlight a memory-scaling property after isolating an experiment. 

\begin{figure}[b]
\centering
\includegraphics[width=\columnwidth]{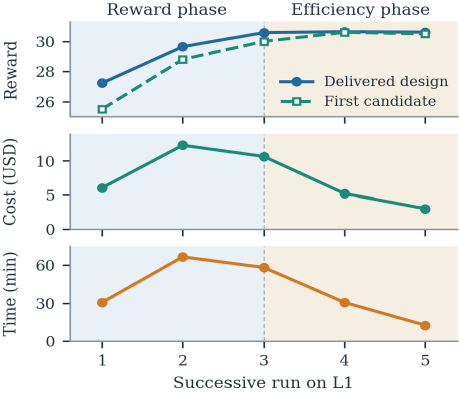}
\Description{Three line plots of reward, cost and time over five successive runs of prompt L1, divided into a reward phase and an efficiency phase.}
\caption{Five successive runs of L1 in \sys starting from empty memory. During the first few runs of \sys, reward is maximized, corresponding with increased agent cost and generation time. Once rewards plateau, \sys maintains them at high efficiency.}
\label{fig:memory}
\vspace{-15pt}
\end{figure}

\textbf{Memory provides overall rewards while reducing generation time and cost;} We observe this as memory reduces the reasoning load required of \sys agents, preventing repeated mistakes with a warm-start behavior through memory recall. Across the evaluated prompts/scenarios, we measured a 20\% reduction in cost (when using a frontier model) and wall time with the simultaneous 29\% reward increase (Figure~\ref{fig:overall-mem}, \ref{app:additional}). Combined with reward tuning (\S\ref{sec:results-weights}), \sys builds upon itself, teaches itself lessons, and makes usage significantly more efficient.

\textbf{Memory has a twofold scaling behavior in \sys performance: a reward phase and an efficiency phase.} Figure~\ref{fig:memory} visualizes these two phases. In early iterations, each run leans on its predecessor's design as a floor and explores upward. In the efficiency phase, the reward plateaus while cost falls from \$10.65 to \$3.00 due to reduced \sys internal iterations and overall simulator calls. Wall time also collapses from 58 to 13~min. Finally, the reward of each run's first candidate rises from 25.5 to 30.5, so memory turns the first candidate into the previous best and leaves the Engineer less to refine. However, as \sys optimizes for its specific deployment scenario, the generation's robustness will deteriorate. For example, as we improved the reward in Figure~\ref{fig:memory}, we increased the data rate, resulting in a lower SNR margin. This further emphasizes the importance of prompting and reward design.

\subsection{\textbf{Theory-augmented Rewards}} 
\label{subsec:theory-aug-reward}

RLHF, RLVR, and GRPO use rewards to update model weights during training, whereas ALDIS keeps the weights frozen and uses the reward to guide radio design at test time. Even after a design meets its requirements, the gap between measured goodput and Shannon capacity tells the model how much room for improvement remains.

\begin{figure}[t]
    \centering
    \includegraphics[width=\linewidth]{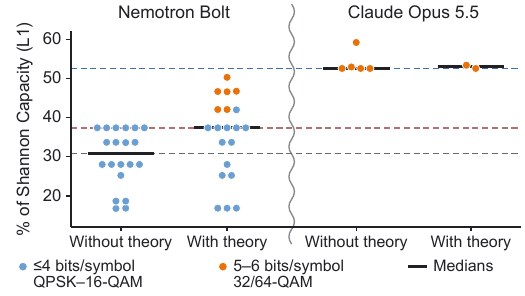}
    \Description{Dot plot of goodput as a percentage of Shannon capacity on prompt L1 for Nemotron 3.5 Bolt and Claude Opus 5.5, with and without theory augmentation, with the medians marked.}
    \caption{Capacity-Augmented Rewarding gives the model a theoretical bound as a target for improving a radio design at test time. In initial runs, Nemotron's median goodput increased from 31\% to 37\% of capacity (19\% improvement) and broke the prior rate ceiling as Nemotron built schemes with 5--6 bits per symbol, narrowing the frontier gap without post-training.}
    \label{fig:comm_theory_reward}
\end{figure}

{Specifically, in our experiment, the theory-augmented reward supplies that gap to the model:
\begin{equation}
R_T = R + \lambda\left[10\log_{10}\frac{2^{G/B}-1}{\gamma_A}\right]^+ - \mu\left[10\log_{10}\frac{P_{\mathrm{ref}}}{P}\right]^+
\end{equation}
Here $G$ is goodput (Table~\ref{tab:metrics}), $B$ the allowed bandwidth, $P$ the transmit power, and $[x]^+=\max(x,0)$. The channel SNR at full power, $\gamma_C = P_{\mathrm{ref}}/(N_0B)$, gives Shannon capacity $C = B\log_2(1+\gamma_C)$. A threshold $A$~dB below it, $\gamma_A = \gamma_C 10^{-A/10}$, gives $G_A = B\log_2(1+\gamma_A)$. The bonus is zero up to $G_A$ and grows to $\lambda A$ at capacity, while the last term penalizes unused transmit power. Because the ceiling is set by physics, $R_T$ turns an open-ended score into a known target. For the narrowband link prompt L1 (Appendix~\ref{app:prompts}), $B=800$~kHz, and we use $A=20$~dB, $\lambda=5$, and $\mu=1$. This gives $G_A = 2.29$~Mb/s, or 30.8\% of $C = 7.435$~Mb/s. Figure~\ref{fig:comm_theory_reward} reports $G/C$.}

With eight design iterations per run in both conditions, theory augmentation raised Nemotron~3.5 Bolt's median goodput from 31\% to 37\% of capacity (Figure ~\ref{fig:comm_theory_reward}). Seven of 20 augmented runs surpassed the best control, six of them with 32/64-QAM, while all 20 controls stayed at or below 16-QAM. Nemotron's best augmented design reached 50\% of capacity, within three percentage points of the Claude Opus~5.5 median. Claude Opus~5.5, in contrast, already selects 32/64-QAM without the term, and its median stays at 53\% with it. The frontier model thus appears to find this headroom on its own, whereas the smaller model needs it stated in the reward. This indicates that incorporating communications theory into the agentic loop can improve radio code generation from smaller models without additional fine-tuning. The same pattern holds on a fading channel (Appendix~\ref{app:theory-d7}). On a 3GPP NR line-of-sight channel, theory augmentation raises Nemotron's median goodput from 17.3\% to 19.8\% of the rate ceiling for that channel, and to 25.4\% when combined with memory caching (\S\ref{sec:results-memory}), while Claude Opus~5.5 is again unchanged.

\section{Hardware-in-the-Loop Harness using Lab Emulation}
\label{sec:hitl}
In this section, we expand the agentic harness to capture realistic hardware effects by allowing it access to real SDRs and a channel emulator, as well as limited site-specific measurements when available. This hardware-in-the-loop (HITL) improves on the generated TX/RX radio code far beyond what is possible via the SITL branch alone as described in \S\ref{sec:sitl} (see Figure ~\ref{fig:sys_overview} for the two parallel code generation pathways). In the SITL approach, the agents access the standards specifications and hardware data sheets, which do not capture site-and node-specific characteristics. Ultimately, the generated TX/Rx flowgraphs are executed (i) on a given pair of deployed radios (with unknown gains, offsets, etc.), (ii) in a specific propagation environment (impacting multipath, path-loss), and, (iii) with any computation for processing the RF signals at either end of the link must be completed in real time (buffer over-write at the receiver SDR is a commonly observed outcome if the sampling rate is mismatched). In this section, we show the first step of setting up an agentic harness with HITL that accesses a channel emulator and real SDRs in the lab, and then progress to the benefits of agents accessing site-specific measurements collected over-the-air in the subsequent \S\ref{sec:livedemo}.

\subsection{Hardware Path Design}
\label{sec:hitlDesign}
 \sys takes advantage of the three things observable only by accessing real hardware. \S\ref{sec:hitl_init} addresses (i), ensuring radio-specific settings are initialized properly. \S\ref{sec:link_measurement} addresses (ii), measuring the environment between the radios. Finally, \S\ref{sec:live_run} addresses (iii), orchestrating a live-run to validate that the host sampling rate keeps up with the SDR front-end. 
\begin{figure}[t]
    \centering
    \includegraphics[width=0.85\linewidth]{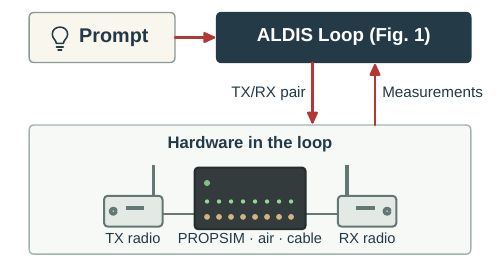}\par
    \nointerlineskip\vspace{3pt}
    \includegraphics[width=0.9\linewidth]{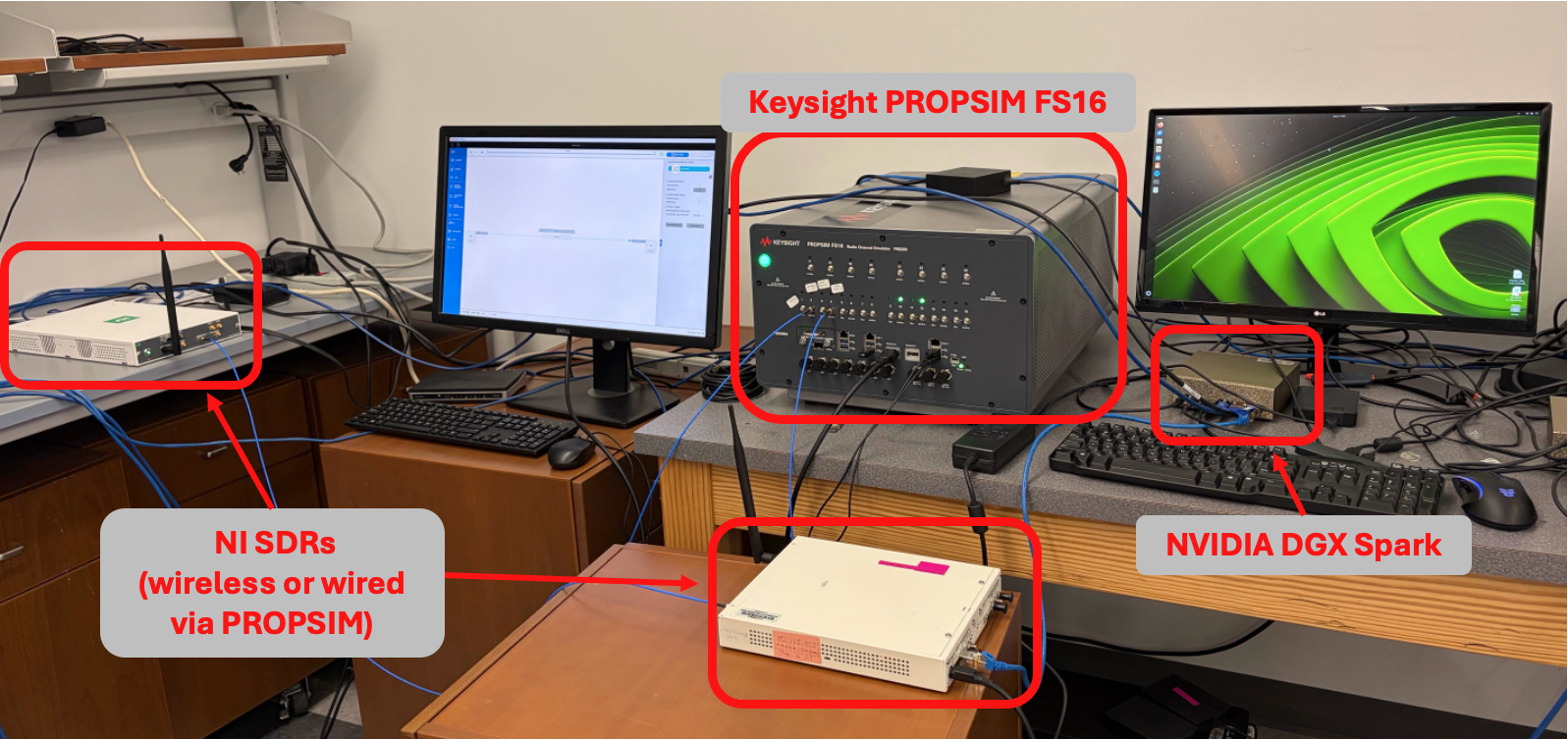}
    \Description{Top: diagram of the hardware-in-the-loop path, in which the ALDIS loop sends a TX/RX pair to a TX radio, a PROPSIM, air or cable link, and an RX radio, and receives measurements. Bottom: photograph of the lab bench with the SDRs, the Keysight PROPSIM channel emulator and the compute node.}
    \caption{\sys HITL Bench runs each Tx/Rx pair on physical radios over the air or through an emulated channel via PROPSIM Agent (\S~\ref{sec:PROPSIM}), and uses real measurements to guide generation. The lower panel shows the HITL bench in the GENESYS Lab at UT Austin.}
    \label{fig:hitl-bench-setup}
    \vspace{-5pt}
\end{figure}

\subsubsection{HITL initialization} 
\label{sec:hitl_init}
Before \sys can utilize HITL, it needs to know the emulation configuration and permissions, referred to as the \emph{bench}. The bench is declared once per host. \sys discovers the radios, ports, and ranges that it can see. The user provides access guardrails, i.e., which port transmits and whether they share a frequency reference. \sys checks the declaration and reports each problem with its fix without applying it. Before each run, the user states the band and the transmit gain cap and must agree to a printed summary of the experiment configuration as obtained by the agents in the above initialization phase. %
In addition, during the \sys HITL generation, every transmission is checked against the limits of the hardware and the confirmed user-prompted thresholds. The agents cannot edit the limits or invoke a transmit command on their own.%

\subsubsection{Link analysis prior to code generation}
\label{sec:link_measurement}
To align channel conditions with user requirements, \sys coarsely sounds the RF environment. Path loss and noise depend on the frequency and sample rate of a run, so they are measured per run instead of once at the set-up. \sys sends one short tone, which gives the path loss and CFO, and it sets the receive gain so that a full-scale transmission arrives near $-15$\,dBFS. This leaves headroom for signal peaks and for other users of the band. It then takes a receive-only capture, which gives the noise floor and the occupancy of the band. The Planner thus knows the $E_b/N_0$ of the target deployment link before generating the Tx/Rx code. We then align the simulation and hardware bench at the link level specified in the requirements, defaulting to the level measured on the bench.

\subsubsection{Scoring generated code candidates on the bench} 
With SITL and HITL benches aligned, simulation serves as a gate to candidate TX/Rx pair generation. Such a pair is transmitted only if its simulated link decodes, does not clip, and stays within requirements. Otherwise, it scores zero and no waveform is sent. A candidate TX/RX pair that passes the simulation gate then uses its transmitter to transmit five bursts that the receiver records, and its receiver flowgraph runs on each recording. These recordings keep the result repeatable, reusing the scoring code of the simulation. It also allows any changes to only the receiver to be scored again without another transmission. Each recording is unmodified, including the noise before the burst and any other signal on the air to match what the receiver truly observes. The reward is determined by the median over the five bursts so that high variance transients in the environment do not decide the score.
\subsubsection{Live run before completion} 
\label{sec:live_run}
To show that a receiver keeps up in real time, the current best candidate GNURadio flowgraphs must also pass one live run, where both TX and RX flowgraphs must execute on the radios within requirements. The run {\emph{passes} if: neither end underflows, overflows, or loses packets, the payload is delivered, the graphs satisfy integrity measures (e.g. not hardcoded payloads) similar to SITL (\S\ref{sec:sitl}), and the BER is at most ten times the replay BER, with a floor of $10^{-4}$. A failed live run gives zero reward and passes its reasons to the next iteration. 

\begin{figure*}[b]
\centering
\includegraphics[width=1.0\textwidth]{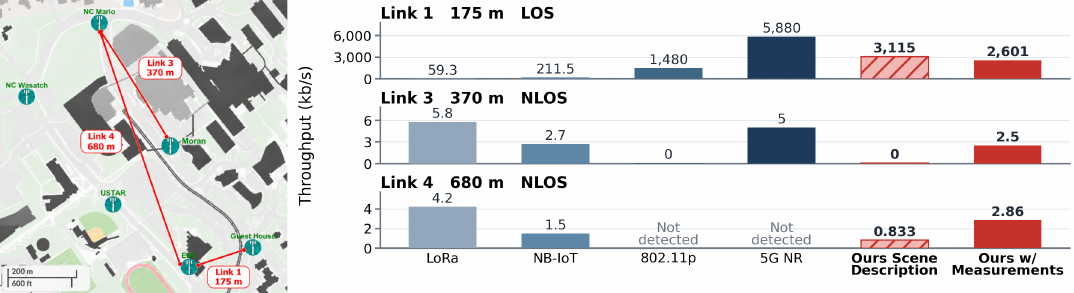}
\Description{Campus map of three POWDER links next to bar charts of throughput for LoRa, NB-IoT, 802.11p, 5G NR and two ALDIS designs on each link.}
\caption{Over-the-air deployment on NSF POWDER platform~\cite{breen2021powder}. In all cases, \sys finds a performant link that can improve with scene measurements across distances ranging from 175-680m, even where some standards fail.}
\label{fig:powder}
\end{figure*}

\subsection{PROPSIM Agent}
\label{sec:PROPSIM}
The lab-emulator bench above cannot test a design for a \emph{deployed} scene, such as a receiver in a moving vehicle. For such requirements, we place a Keysight PROPSIM channel emulator~\cite{keysight_propsim} connected via RF coax cables to the TX/RX radios (Figure~\ref{fig:hitl-bench-setup}), so that the bench realizes the channel model that the matcher selected for the run (\S\ref{sec:intake}) and that the simulation uses. Because an instrument that drives a receive port adds risk, a dedicated agent decides only what requires judgment, and deterministic harness code sends every command. Implementation details of how the PROPSIM channel is chosen and how \sys commands the instrument with the radios safely can be found in Appendix ~\ref{app:propsim_channel} and Appendix ~\ref{app:propsim_safety}, respectively.

\section{ALDIS using At-scale Deployment}
\label{sec:livedemo}
The SITL loop and cabled PROPSIM HITL tests described above, although fully accessible by the agents, use controlled conditions. Stochastic channel models use a limited set of taps to approximate the real world. In live deployments, multipath from buildings and vehicles changes over time, other transmitters may compete in the band, and hardware can differ from its datasheet. Signal classifiers and radio-fingerprinting models illustrate the risk, as their accuracy can degrade sharply over the air, even when they perform well on synthetic or lab-collected data~\cite{oshea2018overtheair,alshawabka2020exposing,trudeau2026measure}. This motivated our over-the-air validation of \sys on POWDER~\cite{breen2021powder}, a city-scale testbed operated by the University of Utah under the NSF PAWR program. Its remotely programmable radios are distributed across campus, allowing generated flowgraphs to configure the nodes and run unchanged over live urban links.

We use POWDER's dense-deployment sites (Figure~\ref{fig:powder}), each equipped with an Ettus USRP B210, and operate in a reserved 10~MHz CBRS-band channel from 3.555 to 3.565~GHz. For each link, we evaluate two prompts that ask \sys to maximize throughput within 10~MHz at a BER of at most $10^{-4}$. The \emph{scene-description} prompt gives the link distance and line-of-sight condition along with these constraints. The \emph{measurement} prompt adds the link's measured noise density in dBFS/Hz, the simulator's units, so the design loop can use it directly (\S\ref{sec:sitl}). As baselines, we report the highest rate that LoRa~\cite{semtech2015lora}, NB-IoT~\cite{wang2017nbiot}, IEEE~802.11p~\cite{ieee80211p}, and 5G~NR~\cite{ts38214} can each reliably support on each link. We generate their I/Q sequences with MATLAB transceivers and transmit them over the air on POWDER.

\begin{figure}[t]
    \centering
    \includegraphics[width=\linewidth]{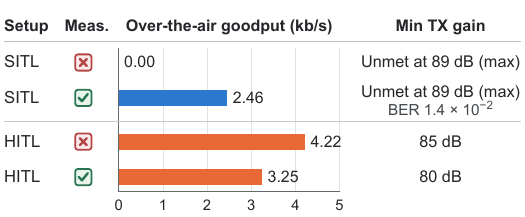}
    \Description{Chart of over-the-air goodput for four ALDIS designs on POWDER Link 3, generated with SITL or HITL, with and without the link measurement in the prompt.}
    \caption{Over-the-air goodput of four \sys designs on POWDER Link~3, with
and without the link measurement in the prompt. Both HITL designs meet the target below maximum gain and outdeliver both SITL designs, which miss it even at maximum gain.}
    \label{fig:sitl-vs-hilt}
\end{figure}

\subsection{Link Design Across Campus}
\label{sec:ota-campus}

\textbf{\sys-Generated links work over real channels, across regimes that standards divide among themselves.} With measurements, \sys meets its specification on Links 1 and 4 in Figure~\ref{fig:powder}. Measured throughput spans three orders of magnitude, from 2.6~Mb/s over 175~m LOS to 2.5 and 2.86~kb/s over 370 and 680~m NLOS. No single standard covers this range. 5G~NR reaches 5.88~Mb/s on Link~1 but is not detected on Link~4, 802.11p delivers only on Link~1, and LoRa and NB-IoT reach every link but are capped at 59 and 212~kb/s on Link~1. \sys instead re-derives its scheme per link. It delivers 44$\times$ LoRa and 12$\times$ NB-IoT on Link~1, and 1.9$\times$ NB-IoT on Link~4, where NR and 802.11p are not detected. On every link, its measured throughput lies within a factor of 2.4 of the best standard's measured rate.

\textbf{Role of site-specific measurement feedback.} Using SITL a scene description yields working designs on Links~1 and~4, but the Link~3 design delivers no payload. Adding the measured noise density to the prompt leads \sys to replace the single carrier with six frequency-diverse subcarriers and maximal-ratio combining. This change raises Link~3 throughput from 0 to 2.5~kb/s, although the design still misses the BER target. The same prompt refinement raises Link~4 throughput by $3.4\times$, while Link~1 throughput falls by 16\%. The hardware-in-the-loop path gives \sys another way to use measurements: it evaluates candidate designs directly on radios. For Link~3, the HITL design generated from the scene description alone delivers 4.22~kb/s and meets the BER target (Figure~\ref{fig:sitl-vs-hilt}). When the link measurement is also supplied, \sys designs for the harsher measured channel and delivers a more conservative 3.25~kb/s.

\subsection{Link Design Under Interference}
\label{sec:ota-jammer}

\textbf{\sys's design is unaffected by an interferer that degrades every standard.} We run Link~2 (Moran $\rightarrow$ Guest House, 350~m) while an interferer at EBC transmits Gaussian noise toward Guesthouse (Figure~\ref{fig:powder-jammer}). \sys is designed based on a requirement that describes the interference in the prompt. With the interferer on, LoRa falls from 11.5 to 2.28~kb/s (an 80\% loss), NB-IoT from 3.90 to 0.38~kb/s (90\%), and 5G~NR from 2.50~kb/s to zero. 802.11p is not detected. The \sys design delivers 14.29~kb/s in both conditions: the highest throughput on this link even without jamming, and 6.3$\times$ LoRa and 38$\times$ NB-IoT with the interferer on.

\textbf{A link designed around its interferer.} A standard handles interference with mechanisms fixed at design time, so an interferer it was not built for appears as lost SINR. \sys instead treats the interferer as part of the requirement and shapes both waveform and receiver around it, moving the spectral content and information away from the interferer. %

\section{Conclusion}
\label{sec:conclusion}

\sys turns high-level requirements into working GNU Radio links by using measured performance as a verifiable reward to guide the design of transmitter--receiver pairs. Its central contribution is a feedback loop that can revise an entire communication scheme when a link falls short. In simulation, this raised the fraction of feasible designs from 30\% with direct prompting to 97\% with Claude Opus~5.5. On POWDER, generated designs met their requirements across three campus links, including a 680~m non-line-of-sight path. In addition, the ALDIS generated design kept its throughput under an interference scenario that cut LoRa, NB-IoT, and 5G~NR by 80\% or more. Importantly, adding the gap to Shannon capacity to the reward raised Nemotron~3.5 Bolt's median goodput 6\%, with the best Nemotron design reaching within three percentage points of Claude’s median under the same harness. This suggests that a well-designed harness combined with communications theoretical bounds can bring open-weight models within reach of frontier models.

\begin{figure}[t]
\centering
\includegraphics[width=\columnwidth]{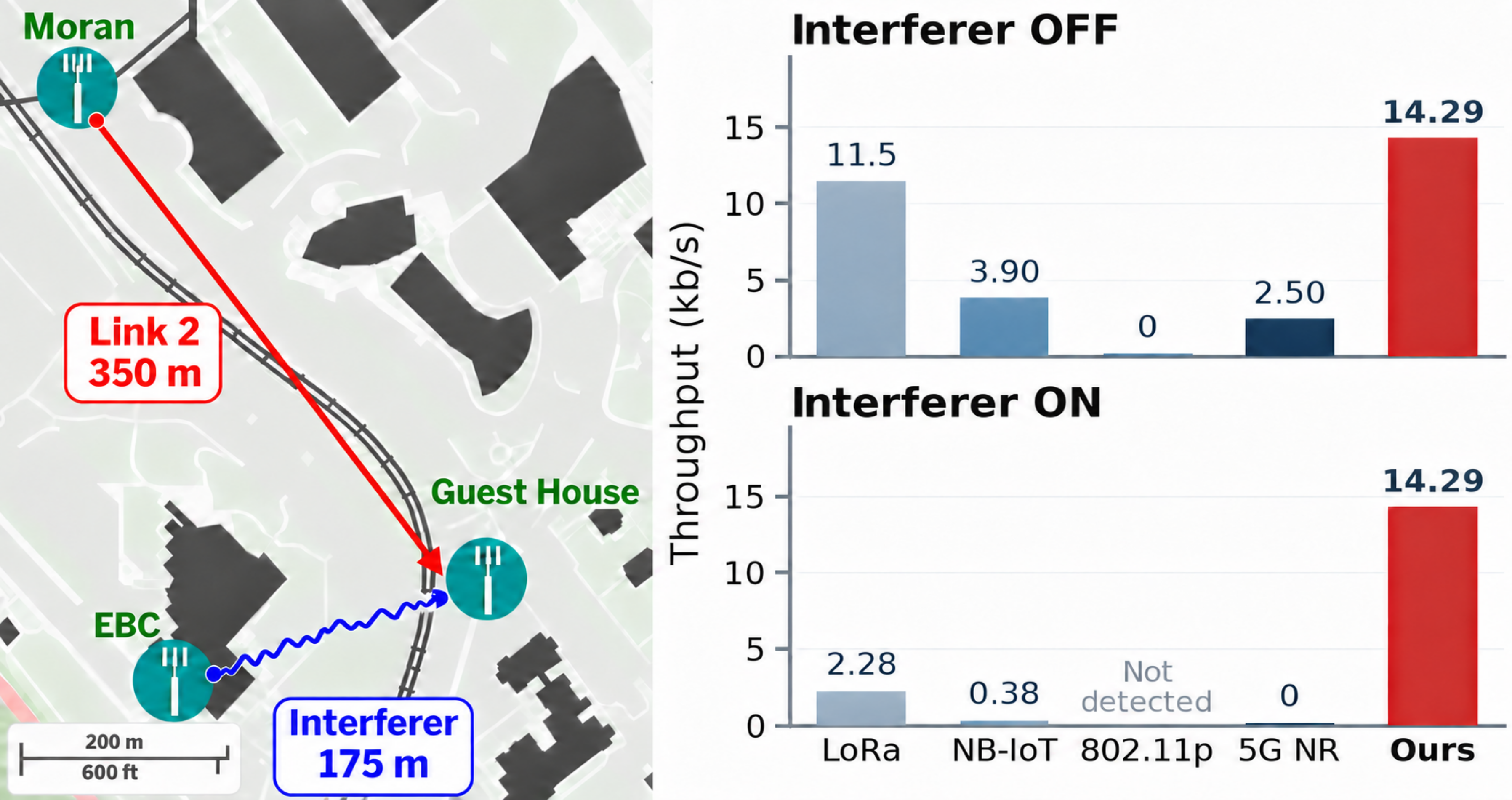} %
\Description{Map of Link 2 with an interferer at EBC next to bar charts of throughput for LoRa, NB-IoT, 802.11p, 5G NR and ALDIS with the interferer off and on.}
\caption{Using Link~2 with a close mid-band interferer at EBC, comparing \sys to baseline standards. \sys can design for interference beating throughput of other systems by 6.3$\times$.}
\label{fig:powder-jammer}
\end{figure}

\section{Acknowledgments}
\label{sec:acknowledgments}
Supported by the Intelligence Advanced Research Projects Activity (IARPA) via Department of Interior/Interior Business Center (DOI/IBC) contract number 140D0426C0079. The U.S.
Government is authorized to reproduce and distribute reprints for Governmental purposes notwithstanding any copyright annotation thereon. {\em Disclaimer:} The views and conclusions contained herein are those of the authors and should not be interpreted as necessarily representing the official policies or endorsements, either expressed or implied, of IARPA,
DOI/IBC, or the U.S. Government.

This research was also supported by the Wireless
Networking and Communications Group (WNCG) Industrial Affiliates Program, and NSF Grants 2505865 (IFML) and 2112471 (AI-EDGE).
We are grateful for
computing support on the GenAI and Vista GPU clusters through the Center for Generative AI (CGAI) and the Texas Advanced
Computing Center (TACC) at the University of Texas at Austin.

\section{Generative AI Usage Disclosure}
All ideas presented in this work originate with the authors, including the problem formulation, the design of \sys, the experimental methodology, and the design of all figures and tables. The manuscript was first drafted by the authors; generative AI tools were then used to polish, edit, and iteratively refine this draft for clarity and concision, without contributing new technical content. Generative AI tools were also used to assist with code implementation under the authors' direction. The authors reviewed, tested, and validated all AI-assisted code and text, and take full responsibility for the content of this paper. Separately, LLMs are a core component of \sys itself, as described in \S\ref{sec:overview}.

\bibliographystyle{ACM-Reference-Format}
\bibliography{references}


\begin{thebibliography}{49}


\ifx \showCODEN    \undefined \def \showCODEN     #1{\unskip}     \fi
\ifx \showISBNx    \undefined \def \showISBNx     #1{\unskip}     \fi
\ifx \showISBNxiii \undefined \def \showISBNxiii  #1{\unskip}     \fi
\ifx \showISSN     \undefined \def \showISSN      #1{\unskip}     \fi
\ifx \showLCCN     \undefined \def \showLCCN      #1{\unskip}     \fi
\ifx \shownote     \undefined \def \shownote      #1{#1}          \fi
\ifx \showarticletitle \undefined \def \showarticletitle #1{#1}   \fi
\ifx \showURL      \undefined \def \showURL       {\relax}        \fi
\providecommand\bibfield[2]{#2}
\providecommand\bibinfo[2]{#2}
\providecommand\natexlab[1]{#1}
\providecommand\showeprint[2][]{arXiv:#2}

\bibitem[{3GPP}(2025)]%
        {ts38214}
\bibfield{author}{\bibinfo{person}{{3GPP}}.} \bibinfo{year}{2025}\natexlab{}.
\newblock \bibinfo{title}{{NR}; Physical Layer Procedures for Data}.
\newblock \bibinfo{howpublished}{3GPP TS 38.214, V18.5.0 (Release 18)}.
\newblock
\urldef\tempurl%
\url{https://www.etsi.org/deliver/etsi_ts/138200_138299/138214/18.05.00_60/ts_138214v180500p.pdf}
\showURL{%
\tempurl}


\bibitem[A{\"i}t~Aoudia et~al\mbox{.}(2026)]%
        {aitoudia2026telco}
\bibfield{author}{\bibinfo{person}{Fay{\c{c}}al A{\"i}t~Aoudia}, \bibinfo{person}{Jakob Hoydis}, \bibinfo{person}{Sebastian Cammerer}, \bibinfo{person}{Lorenzo Maggi}, \bibinfo{person}{Gian Marti}, {and} \bibinfo{person}{Alexander Keller}.} \bibinfo{year}{2026}\natexlab{}.
\newblock \bibinfo{title}{The {AI} Telco Engineer: Toward Autonomous Discovery of Wireless Communications Algorithms}.
\newblock
\showeprint[arxiv]{2604.19803}~[cs.AI]
\href{https://doi.org/10.48550/arXiv.2604.19803}{doi:\nolinkurl{10.48550/arXiv.2604.19803}}


\bibitem[A{\"i}t~Aoudia et~al\mbox{.}(2025)]%
        {aitaoudia2025sionnart}
\bibfield{author}{\bibinfo{person}{Fay{\c{c}}al A{\"i}t~Aoudia}, \bibinfo{person}{Jakob Hoydis}, \bibinfo{person}{Merlin Nimier-David}, \bibinfo{person}{Baptiste Nicolet}, \bibinfo{person}{Sebastian Cammerer}, {and} \bibinfo{person}{Alexander Keller}.} \bibinfo{year}{2025}\natexlab{}.
\newblock \bibinfo{title}{{Sionna RT}: Technical Report}.
\newblock
\showeprint[arxiv]{2504.21719}
\urldef\tempurl%
\url{https://arxiv.org/abs/2504.21719}
\showURL{%
\tempurl}


\bibitem[Ajjanagadde et~al\mbox{.}(2026)]%
        {nvidia2026nemotronbolt}
\bibfield{author}{\bibinfo{person}{Ganesh Ajjanagadde}, \bibinfo{person}{Chris Alexiuk}, \bibinfo{person}{Luke Alonso}, {et~al\mbox{.}}} \bibinfo{year}{2026}\natexlab{}.
\newblock \bibinfo{title}{{Nemotron 3.5 Bolt 74B-A9B 24GB}: A Hybrid Vision-Language Model for Local AI}.
\newblock
\showeprint[arxiv]{2610.33039}~[cs.CV]
\urldef\tempurl%
\url{https://arxiv.org/abs/2610.33039}
\showURL{%
\tempurl}


\bibitem[Al-Shawabka et~al\mbox{.}(2020)]%
        {alshawabka2020exposing}
\bibfield{author}{\bibinfo{person}{Amani Al-Shawabka}, \bibinfo{person}{Francesco Restuccia}, \bibinfo{person}{Salvatore D’Oro}, \bibinfo{person}{Tong Jian}, \bibinfo{person}{Bruno Costa~Rendon}, \bibinfo{person}{Nasim Soltani}, \bibinfo{person}{Jennifer Dy}, \bibinfo{person}{Stratis Ioannidis}, \bibinfo{person}{Kaushik Chowdhury}, {and} \bibinfo{person}{Tommaso Melodia}.} \bibinfo{year}{2020}\natexlab{}.
\newblock \showarticletitle{Exposing the Fingerprint: Dissecting the Impact of the Wireless Channel on Radio Fingerprinting}. In \bibinfo{booktitle}{\emph{IEEE INFOCOM 2020 - IEEE Conference on Computer Communications}}. \bibinfo{publisher}{IEEE}, \bibinfo{address}{Toronto, ON, Canada}, \bibinfo{pages}{646--655}.
\newblock
\href{https://doi.org/10.1109/INFOCOM41043.2020.9155259}{doi:\nolinkurl{10.1109/INFOCOM41043.2020.9155259}}


\bibitem[Andrews et~al\mbox{.}(2024)]%
        {andrews2024takes}
\bibfield{author}{\bibinfo{person}{Jeffrey~G. Andrews}, \bibinfo{person}{Todd~E. Humphreys}, {and} \bibinfo{person}{Tingfang Ji}.} \bibinfo{year}{2024}\natexlab{}.
\newblock \showarticletitle{{6G} Takes Shape}.
\newblock \bibinfo{journal}{\emph{IEEE BITS the Information Theory Magazine}} \bibinfo{volume}{4}, \bibinfo{number}{1} (\bibinfo{year}{2024}), \bibinfo{pages}{2--24}.
\newblock
\href{https://doi.org/10.1109/MBITS.2024.3504521}{doi:\nolinkurl{10.1109/MBITS.2024.3504521}}


\bibitem[{Anthropic}(2026a)]%
        {anthropic_claude_code}
\bibfield{author}{\bibinfo{person}{{Anthropic}}.} \bibinfo{year}{2026}\natexlab{a}.
\newblock \bibinfo{title}{{Claude Code}}.
\newblock \bibinfo{howpublished}{\url{https://claude.com/product/claude-code}}.
\newblock
\shownote{Accessed November 30, 2026}.
\newblock


\bibitem[{Anthropic}(2026b)]%
        {anthropic2026opus55}
\bibfield{author}{\bibinfo{person}{{Anthropic}}.} \bibinfo{year}{2026}\natexlab{b}.
\newblock \bibinfo{title}{Introducing {Claude Opus 5.5}}.
\newblock \bibinfo{howpublished}{Anthropic}.
\newblock
\urldef\tempurl%
\url{https://www.anthropic.com/claude-opus-5-5}
\showURL{%
\tempurl}


\bibitem[Baur et~al\mbox{.}(2025)]%
        {baur2025evaluation}
\bibfield{author}{\bibinfo{person}{Michael Baur}, \bibinfo{person}{Nurettin Turan}, \bibinfo{person}{Simon Wallner}, {and} \bibinfo{person}{Wolfgang Utschick}.} \bibinfo{year}{2025}\natexlab{}.
\newblock \showarticletitle{Evaluation Metrics and Methods for Generative Models in the Wireless PHY Layer}.
\newblock \bibinfo{journal}{\emph{IEEE Transactions on Machine Learning in Communications and Networking}}  \bibinfo{volume}{3} (\bibinfo{year}{2025}), \bibinfo{pages}{677--689}.
\newblock
\href{https://doi.org/10.1109/TMLCN.2025.3571026}{doi:\nolinkurl{10.1109/TMLCN.2025.3571026}}


\bibitem[Bj{\"o}rnson et~al\mbox{.}(2013)]%
        {bjornson2013hardware}
\bibfield{author}{\bibinfo{person}{Emil Bj{\"o}rnson}, \bibinfo{person}{Michail Matthaiou}, {and} \bibinfo{person}{M{\'e}rouane Debbah}.} \bibinfo{year}{2013}\natexlab{}.
\newblock \showarticletitle{A New Look at Dual-Hop Relaying: Performance Limits with Hardware Impairments}.
\newblock \bibinfo{journal}{\emph{{IEEE} Transactions on Communications}} \bibinfo{volume}{61}, \bibinfo{number}{11} (\bibinfo{date}{Nov.} \bibinfo{year}{2013}), \bibinfo{pages}{4512--4525}.
\newblock
\href{https://doi.org/10.1109/TCOMM.2013.100913.130282}{doi:\nolinkurl{10.1109/TCOMM.2013.100913.130282}}


\bibitem[Breen et~al\mbox{.}(2021)]%
        {breen2021powder}
\bibfield{author}{\bibinfo{person}{Joe Breen}, \bibinfo{person}{Andrew Buffmire}, \bibinfo{person}{Jonathon Duerig}, \bibinfo{person}{Kevin Dutt}, \bibinfo{person}{Eric Eide}, \bibinfo{person}{Anneswa Ghosh}, \bibinfo{person}{Mike Hibler}, \bibinfo{person}{David Johnson}, \bibinfo{person}{Sneha~Kumar Kasera}, \bibinfo{person}{Earl Lewis}, \bibinfo{person}{Dustin Maas}, \bibinfo{person}{Caleb Martin}, \bibinfo{person}{Alex Orange}, \bibinfo{person}{Neal Patwari}, \bibinfo{person}{Daniel Reading}, \bibinfo{person}{Robert Ricci}, \bibinfo{person}{David Schurig}, \bibinfo{person}{Leigh~B. Stoller}, \bibinfo{person}{Allison Todd}, \bibinfo{person}{Jacobus Van~der Merwe}, \bibinfo{person}{Naren Viswanathan}, \bibinfo{person}{Kirk Webb}, {and} \bibinfo{person}{Gary Wong}.} \bibinfo{year}{2021}\natexlab{}.
\newblock \showarticletitle{{POWDER}: Platform for Open Wireless Data-driven Experimental Research}.
\newblock \bibinfo{journal}{\emph{Computer Networks}}  \bibinfo{volume}{197} (\bibinfo{year}{2021}), \bibinfo{pages}{108281}.
\newblock
\href{https://doi.org/10.1016/j.comnet.2021.108281}{doi:\nolinkurl{10.1016/j.comnet.2021.108281}}


\bibitem[Bryant et~al\mbox{.}(2026)]%
        {bryant2026agentic}
\bibfield{author}{\bibinfo{person}{Dan Bryant}, \bibinfo{person}{John Ferguson}, {and} \bibinfo{person}{Megan Moscony}.} \bibinfo{year}{2026}\natexlab{}.
\newblock \bibinfo{title}{Deploying {GNU Radio} in Agentic {AI} Systems}.
\newblock \bibinfo{howpublished}{GNU Radio Conference talk, September 23, 2026}.
\newblock
\urldef\tempurl%
\url{https://events.gnuradio.org/event/28/contributions/886/}
\showURL{%
\tempurl}


\bibitem[David(2025)]%
        {david2025cognitive}
\bibfield{author}{\bibinfo{person}{Paul David}.} \bibinfo{year}{2025}\natexlab{}.
\newblock \showarticletitle{Powering Cognitive Radio with {AI}}.
\newblock \bibinfo{journal}{\emph{Proceedings of the GNU Radio Conference}} \bibinfo{volume}{10}, \bibinfo{number}{1} (\bibinfo{year}{2025}).
\newblock
\urldef\tempurl%
\url{https://pubs.gnuradio.org/index.php/grcon/article/view/155}
\showURL{%
\tempurl}


\bibitem[{GNU Radio Project}(2026)]%
        {gnuradio}
\bibfield{author}{\bibinfo{person}{{GNU Radio Project}}.} \bibinfo{year}{2026}\natexlab{}.
\newblock \bibinfo{title}{{GNU Radio}}.
\newblock \bibinfo{howpublished}{Open-source software}.
\newblock
\shownote{Accessed November 9, 2026}.
\newblock
\urldef\tempurl%
\url{https://www.gnuradio.org}
\showURL{%
\tempurl}


\bibitem[Goldsmith and Varaiya(1997)]%
        {goldsmith1997capacity}
\bibfield{author}{\bibinfo{person}{Andrea~J. Goldsmith} {and} \bibinfo{person}{Pravin~P. Varaiya}.} \bibinfo{year}{1997}\natexlab{}.
\newblock \showarticletitle{Capacity of Fading Channels with Channel Side Information}.
\newblock \bibinfo{journal}{\emph{{IEEE} Transactions on Information Theory}} \bibinfo{volume}{43}, \bibinfo{number}{6} (\bibinfo{date}{Nov.} \bibinfo{year}{1997}), \bibinfo{pages}{1986--1992}.
\newblock
\href{https://doi.org/10.1109/18.641562}{doi:\nolinkurl{10.1109/18.641562}}


\bibitem[{Google}(2026)]%
        {google_gemini}
\bibfield{author}{\bibinfo{person}{{Google}}.} \bibinfo{year}{2026}\natexlab{}.
\newblock \bibinfo{title}{{Gemini CLI}}.
\newblock \bibinfo{howpublished}{Open-source software, \url{https://github.com/google-gemini/gemini-cli}}.
\newblock
\shownote{Accessed December 1, 2026}.
\newblock


\bibitem[Hassibi and Hochwald(2003)]%
        {hassibi2003training}
\bibfield{author}{\bibinfo{person}{Babak Hassibi} {and} \bibinfo{person}{Bertrand~M. Hochwald}.} \bibinfo{year}{2003}\natexlab{}.
\newblock \showarticletitle{How Much Training Is Needed in Multiple-Antenna Wireless Links?}
\newblock \bibinfo{journal}{\emph{{IEEE} Transactions on Information Theory}} \bibinfo{volume}{49}, \bibinfo{number}{4} (\bibinfo{date}{April} \bibinfo{year}{2003}), \bibinfo{pages}{951--963}.
\newblock
\href{https://doi.org/10.1109/TIT.2003.809594}{doi:\nolinkurl{10.1109/TIT.2003.809594}}


\bibitem[Hoydis et~al\mbox{.}(2023)]%
        {hoydis2023sionnart}
\bibfield{author}{\bibinfo{person}{Jakob Hoydis}, \bibinfo{person}{Fay{\c{c}}al A{\"i}t~Aoudia}, \bibinfo{person}{Sebastian Cammerer}, \bibinfo{person}{Merlin Nimier-David}, \bibinfo{person}{Nikolaus Binder}, \bibinfo{person}{Guillermo Marcus}, {and} \bibinfo{person}{Alexander Keller}.} \bibinfo{year}{2023}\natexlab{}.
\newblock \showarticletitle{{Sionna RT}: Differentiable Ray Tracing for Radio Propagation Modeling}. In \bibinfo{booktitle}{\emph{2023 IEEE Globecom Workshops (GC Wkshps)}}. \bibinfo{publisher}{IEEE}, \bibinfo{address}{Kuala Lumpur, Malaysia}, \bibinfo{pages}{317--321}.
\newblock
\href{https://doi.org/10.1109/GCWkshps58843.2023.10465179}{doi:\nolinkurl{10.1109/GCWkshps58843.2023.10465179}}


\bibitem[Hoydis et~al\mbox{.}(2021)]%
        {hoydis2021ainative}
\bibfield{author}{\bibinfo{person}{Jakob Hoydis}, \bibinfo{person}{Fay{\c{c}}al A{\"i}t~Aoudia}, \bibinfo{person}{Alvaro Valcarce}, {and} \bibinfo{person}{Harish Viswanathan}.} \bibinfo{year}{2021}\natexlab{}.
\newblock \showarticletitle{Toward a {6G} {AI}-Native Air Interface}.
\newblock \bibinfo{journal}{\emph{IEEE Communications Magazine}} \bibinfo{volume}{59}, \bibinfo{number}{5} (\bibinfo{year}{2021}), \bibinfo{pages}{76--81}.
\newblock
\showeprint[arxiv]{2012.08285}
\href{https://doi.org/10.1109/MCOM.001.2001187}{doi:\nolinkurl{10.1109/MCOM.001.2001187}}


\bibitem[Hoydis et~al\mbox{.}(2022)]%
        {hoydis2022sionna}
\bibfield{author}{\bibinfo{person}{Jakob Hoydis}, \bibinfo{person}{Sebastian Cammerer}, \bibinfo{person}{Fay{\c{c}}al A{\"i}t~Aoudia}, \bibinfo{person}{Avinash Vem}, \bibinfo{person}{Nikolaus Binder}, \bibinfo{person}{Guillermo Marcus}, {and} \bibinfo{person}{Alexander Keller}.} \bibinfo{year}{2022}\natexlab{}.
\newblock \bibinfo{title}{{Sionna}: An Open-Source Library for Next-Generation Physical Layer Research}.
\newblock
\showeprint[arxiv]{2203.11854}~[cs.IT]
\href{https://doi.org/10.48550/arXiv.2203.11854}{doi:\nolinkurl{10.48550/arXiv.2203.11854}}


\bibitem[{IEEE}(2010)]%
        {ieee80211p}
\bibfield{author}{\bibinfo{person}{{IEEE}}.} \bibinfo{year}{2010}\natexlab{}.
\newblock \bibinfo{title}{{IEEE} Standard for Information Technology--Local and Metropolitan Area Networks--Specific Requirements--Part 11: Wireless {LAN} Medium Access Control ({MAC}) and Physical Layer ({PHY}) Specifications Amendment 6: Wireless Access in Vehicular Environments}.
\newblock \bibinfo{howpublished}{IEEE Std 802.11p-2010}.
\newblock
\href{https://doi.org/10.1109/IEEESTD.2010.5514475}{doi:\nolinkurl{10.1109/IEEESTD.2010.5514475}}


\bibitem[{ITU-R}(2023)]%
        {itu2023imt2030}
\bibfield{author}{\bibinfo{person}{{ITU-R}}.} \bibinfo{year}{2023}\natexlab{}.
\newblock \bibinfo{title}{Framework and Overall Objectives of the Future Development of {IMT} for 2030 and Beyond}.
\newblock \bibinfo{howpublished}{Recommendation ITU-R M.2160-0}.
\newblock
\urldef\tempurl%
\url{https://www.itu.int/rec/R-REC-M.2160-0-202311-I}
\showURL{%
\tempurl}


\bibitem[Jain et~al\mbox{.}(2025)]%
        {jain2025livecodebench}
\bibfield{author}{\bibinfo{person}{Naman Jain}, \bibinfo{person}{King Han}, \bibinfo{person}{Alex Gu}, \bibinfo{person}{Wen-Ding Li}, \bibinfo{person}{Fanjia Yan}, \bibinfo{person}{Tianjun Zhang}, \bibinfo{person}{Sida Wang}, \bibinfo{person}{Armando Solar-Lezama}, \bibinfo{person}{Koushik Sen}, {and} \bibinfo{person}{Ion Stoica}.} \bibinfo{year}{2025}\natexlab{}.
\newblock \showarticletitle{LiveCodeBench: Holistic and Contamination Free Evaluation of Large Language Models for Code}. In \bibinfo{booktitle}{\emph{International Conference on Learning Representations}}, \bibfield{editor}{\bibinfo{person}{Y.~Yue}, \bibinfo{person}{A.~Garg}, \bibinfo{person}{N.~Peng}, \bibinfo{person}{F.~Sha}, {and} \bibinfo{person}{R.~Yu}} (Eds.), Vol.~\bibinfo{volume}{2025}. \bibinfo{publisher}{OpenReview.net}, \bibinfo{address}{Singapore}, \bibinfo{pages}{58791--58831}.
\newblock
\urldef\tempurl%
\url{https://proceedings.iclr.cc/paper_files/paper/2025/file/94074dd5a072d28ff75a76dabed43767-Paper-Conference.pdf}
\showURL{%
\tempurl}


\bibitem[Jimenez et~al\mbox{.}(2024)]%
        {jimenez2024swebench}
\bibfield{author}{\bibinfo{person}{Carlos~E. Jimenez}, \bibinfo{person}{John Yang}, \bibinfo{person}{Alexander Wettig}, \bibinfo{person}{Shunyu Yao}, \bibinfo{person}{Kexin Pei}, \bibinfo{person}{Ofir Press}, {and} \bibinfo{person}{Karthik Narasimhan}.} \bibinfo{year}{2024}\natexlab{}.
\newblock \showarticletitle{{SWE-bench}: Can Language Models Resolve Real-World {GitHub} Issues?}. In \bibinfo{booktitle}{\emph{International Conference on Learning Representations}}. \bibinfo{publisher}{OpenReview.net}, \bibinfo{address}{Vienna, Austria}, \bibinfo{pages}{54107--54157}.
\newblock
\urldef\tempurl%
\url{https://arxiv.org/abs/2310.06770}
\showURL{%
\tempurl}


\bibitem[{Keysight Technologies}(2026)]%
        {keysight_propsim}
\bibfield{author}{\bibinfo{person}{{Keysight Technologies}}.} \bibinfo{year}{2026}\natexlab{}.
\newblock \bibinfo{title}{{F8820B PROPSIM FS16} Channel Emulator}.
\newblock \bibinfo{howpublished}{\url{https://www.keysight.com/us/en/product/F8820B/f8820b-propsim-fs16-channel-emulator.html}}.
\newblock
\shownote{Accessed November 30, 2026}.
\newblock


\bibitem[Lambert et~al\mbox{.}(2024)]%
        {lambert2024tulu3}
\bibfield{author}{\bibinfo{person}{Nathan Lambert}, \bibinfo{person}{Jacob Morrison}, \bibinfo{person}{Valentina Pyatkin}, \bibinfo{person}{Shengyi Huang}, \bibinfo{person}{Hamish Ivison}, \bibinfo{person}{Faeze Brahman}, \bibinfo{person}{Lester James~V. Miranda}, \bibinfo{person}{Alisa Liu}, \bibinfo{person}{Nouha Dziri}, \bibinfo{person}{Shane Lyu}, \bibinfo{person}{Yuling Gu}, \bibinfo{person}{Saumya Malik}, \bibinfo{person}{Victoria Graf}, \bibinfo{person}{Jena~D. Hwang}, \bibinfo{person}{Jiangjiang Yang}, \bibinfo{person}{Ronan Le~Bras}, \bibinfo{person}{Oyvind Tafjord}, \bibinfo{person}{Chris Wilhelm}, \bibinfo{person}{Luca Soldaini}, \bibinfo{person}{Noah~A. Smith}, \bibinfo{person}{Yizhong Wang}, \bibinfo{person}{Pradeep Dasigi}, {and} \bibinfo{person}{Hannaneh Hajishirzi}.} \bibinfo{year}{2024}\natexlab{}.
\newblock \bibinfo{title}{{T{\"u}lu} 3: Pushing Frontiers in Open Language Model Post-Training}.
\newblock
\showeprint[arxiv]{2411.15124}~[cs.CL]
\urldef\tempurl%
\url{https://arxiv.org/abs/2411.15124}
\showURL{%
\tempurl}


\bibitem[Lei et~al\mbox{.}(2026a)]%
        {radiomaster2026}
\bibfield{author}{\bibinfo{person}{Jiazhen Lei}, \bibinfo{person}{Yuxin Sha}, \bibinfo{person}{Tianze Cao}, \bibinfo{person}{Sihan Wang}, \bibinfo{person}{Bingbing Wang}, \bibinfo{person}{Zeming Yang}, \bibinfo{person}{Fengyuan Zhu}, {and} \bibinfo{person}{Xiaohua Tian}.} \bibinfo{year}{2026}\natexlab{a}.
\newblock \bibinfo{title}{{RadioMaster}: Multi-Agent System for Autonomous Radio Signal Generation}.
\newblock
\showeprint[arxiv]{2606.01862}~[cs.MA]
\href{https://doi.org/10.48550/arXiv.2606.01862}{doi:\nolinkurl{10.48550/arXiv.2606.01862}}


\bibitem[Lei et~al\mbox{.}(2026b)]%
        {lei2026deepradio}
\bibfield{author}{\bibinfo{person}{Jiazhen Lei}, \bibinfo{person}{Yuxin Sha}, \bibinfo{person}{Sihan Wang}, \bibinfo{person}{Wenhui Li}, \bibinfo{person}{Jinyang Sun}, \bibinfo{person}{Chengyu Lu}, {and} \bibinfo{person}{Xiaohua Tian}.} \bibinfo{year}{2026}\natexlab{b}.
\newblock \bibinfo{title}{{DeepRadio}: A Human-Agent Workspace for Physical Radio Development}.
\newblock
\showeprint[arxiv]{2611.09418}~[cs.HC]
\urldef\tempurl%
\url{https://arxiv.org/abs/2611.09418}
\showURL{%
\tempurl}


\bibitem[Liu et~al\mbox{.}(2024)]%
        {liu2024eoh}
\bibfield{author}{\bibinfo{person}{Fei Liu}, \bibinfo{person}{Xialiang Tong}, \bibinfo{person}{Mingxuan Yuan}, \bibinfo{person}{Xi Lin}, \bibinfo{person}{Fu Luo}, \bibinfo{person}{Zhenkun Wang}, \bibinfo{person}{Zhichao Lu}, {and} \bibinfo{person}{Qingfu Zhang}.} \bibinfo{year}{2024}\natexlab{}.
\newblock \showarticletitle{Evolution of Heuristics: Towards Efficient Automatic Algorithm Design Using Large Language Model}. In \bibinfo{booktitle}{\emph{Proceedings of the 41st International Conference on Machine Learning}} \emph{(\bibinfo{series}{Proceedings of Machine Learning Research}, Vol.~\bibinfo{volume}{235})}. \bibinfo{publisher}{PMLR}, \bibinfo{address}{Vienna, Austria}, \bibinfo{pages}{32201--32223}.
\newblock
\showeprint[arxiv]{2401.02051}~[cs.NE]
\urldef\tempurl%
\url{https://arxiv.org/abs/2401.02051}
\showURL{%
\tempurl}


\bibitem[Marojevic et~al\mbox{.}(2020)]%
        {marojevic2020aerpaw}
\bibfield{author}{\bibinfo{person}{Vuk Marojevic}, \bibinfo{person}{Ismail Guvenc}, \bibinfo{person}{Rudra Dutta}, \bibinfo{person}{Mihail~L. Sichitiu}, {and} \bibinfo{person}{Brian~A. Floyd}.} \bibinfo{year}{2020}\natexlab{}.
\newblock \showarticletitle{Advanced Wireless for Unmanned Aerial Systems: {5G} Standardization, Research Challenges, and {AERPAW} Architecture}.
\newblock \bibinfo{journal}{\emph{IEEE Vehicular Technology Magazine}} \bibinfo{volume}{15}, \bibinfo{number}{2} (\bibinfo{year}{2020}), \bibinfo{pages}{22--30}.
\newblock
\href{https://doi.org/10.1109/MVT.2020.2979494}{doi:\nolinkurl{10.1109/MVT.2020.2979494}}


\bibitem[Mazokha et~al\mbox{.}(2026)]%
        {mazokha2026grautopilot}
\bibfield{author}{\bibinfo{person}{Stepan Mazokha}, \bibinfo{person}{George Sklivanitis}, {and} \bibinfo{person}{Gabriel Garcia}.} \bibinfo{year}{2026}\natexlab{}.
\newblock \bibinfo{title}{{gr-autopilot}: An Agentic Framework for Closed-Loop Flowgraph Synthesis with Hardware-in-the-Loop Feedback}.
\newblock \bibinfo{howpublished}{GNU Radio Conference talk, September 23, 2026}.
\newblock
\shownote{Code: \url{https://github.com/C2A2-at-Florida-Atlantic-University/gr-autopilot}}.
\newblock
\urldef\tempurl%
\url{https://events.gnuradio.org/event/28/contributions/867/}
\showURL{%
\tempurl}


\bibitem[McKellips(2004)]%
        {mckellips2004simple}
\bibfield{author}{\bibinfo{person}{Andrew~L. McKellips}.} \bibinfo{year}{2004}\natexlab{}.
\newblock \showarticletitle{Simple tight bounds on capacity for the peak-limited discrete-time channel}. In \bibinfo{booktitle}{\emph{Proceedings of the {IEEE} International Symposium on Information Theory ({ISIT})}}. \bibinfo{publisher}{IEEE}, \bibinfo{address}{Chicago, IL, USA}, \bibinfo{pages}{348}.
\newblock
\href{https://doi.org/10.1109/ISIT.2004.1365385}{doi:\nolinkurl{10.1109/ISIT.2004.1365385}}


\bibitem[Merrill et~al\mbox{.}(2026)]%
        {merrill2026terminalbench}
\bibfield{author}{\bibinfo{person}{Mike~A. Merrill}, \bibinfo{person}{Alexander~G. Shaw}, \bibinfo{person}{Nicholas Carlini}, {et~al\mbox{.}}} \bibinfo{year}{2026}\natexlab{}.
\newblock \showarticletitle{{Terminal-Bench}: Benchmarking Agents on Hard, Realistic Tasks in Command Line Interfaces}. In \bibinfo{booktitle}{\emph{The Fourteenth International Conference on Learning Representations}}. \bibinfo{publisher}{OpenReview.net}, \bibinfo{address}{Rio de Janeiro, Brazil}, \bibinfo{pages}{40903--40986}.
\newblock
\urldef\tempurl%
\url{https://arxiv.org/abs/2601.11868}
\showURL{%
\tempurl}


\bibitem[Mitola and Maguire(1999)]%
        {mitola1999cognitive}
\bibfield{author}{\bibinfo{person}{Joseph Mitola, III} {and} \bibinfo{person}{Gerald~Q. Maguire, Jr.}} \bibinfo{year}{1999}\natexlab{}.
\newblock \showarticletitle{Cognitive Radio: Making Software Radios More Personal}.
\newblock \bibinfo{journal}{\emph{IEEE Personal Communications}} \bibinfo{volume}{6}, \bibinfo{number}{4} (\bibinfo{year}{1999}), \bibinfo{pages}{13--18}.
\newblock
\href{https://doi.org/10.1109/98.788210}{doi:\nolinkurl{10.1109/98.788210}}


\bibitem[Mohammadian and Tellambura(2021)]%
        {mohammadian2021rfimpairments}
\bibfield{author}{\bibinfo{person}{Amirhossein Mohammadian} {and} \bibinfo{person}{Chintha Tellambura}.} \bibinfo{year}{2021}\natexlab{}.
\newblock \showarticletitle{{RF} Impairments in Wireless Transceivers: Phase Noise, {CFO}, and {IQ} Imbalance---A Survey}.
\newblock \bibinfo{journal}{\emph{IEEE Access}}  \bibinfo{volume}{9} (\bibinfo{year}{2021}), \bibinfo{pages}{111718--111791}.
\newblock
\href{https://doi.org/10.1109/ACCESS.2021.3101845}{doi:\nolinkurl{10.1109/ACCESS.2021.3101845}}


\bibitem[Nguyen et~al\mbox{.}(2024)]%
        {nguyen2024misread}
\bibfield{author}{\bibinfo{person}{Sydney Nguyen}, \bibinfo{person}{Hannah~McLean Babe}, \bibinfo{person}{Yangtian Zi}, \bibinfo{person}{Arjun Guha}, \bibinfo{person}{Carolyn~Jane Anderson}, {and} \bibinfo{person}{Molly~Q. Feldman}.} \bibinfo{year}{2024}\natexlab{}.
\newblock \showarticletitle{How Beginning Programmers and Code {LLMs} (Mis)read Each Other}. In \bibinfo{booktitle}{\emph{Proceedings of the CHI Conference on Human Factors in Computing Systems}} \emph{(\bibinfo{series}{CHI '24})}. \bibinfo{publisher}{Association for Computing Machinery}, \bibinfo{address}{New York, NY, USA}, Article \bibinfo{articleno}{651}, \bibinfo{numpages}{26}~pages.
\newblock
\href{https://doi.org/10.1145/3613904.3642706}{doi:\nolinkurl{10.1145/3613904.3642706}}


\bibitem[Novikov et~al\mbox{.}(2025)]%
        {novikov2025alphaevolve}
\bibfield{author}{\bibinfo{person}{Alexander Novikov}, \bibinfo{person}{Ng{\^a}n V{\~u}}, \bibinfo{person}{Marvin Eisenberger}, \bibinfo{person}{Emilien Dupont}, \bibinfo{person}{Po-Sen Huang}, \bibinfo{person}{Adam~Zsolt Wagner}, \bibinfo{person}{Sergey Shirobokov}, \bibinfo{person}{Borislav Kozlovskii}, \bibinfo{person}{Francisco J.~R. Ruiz}, \bibinfo{person}{Abbas Mehrabian}, \bibinfo{person}{M.~Pawan Kumar}, \bibinfo{person}{Abigail See}, \bibinfo{person}{Swarat Chaudhuri}, \bibinfo{person}{George Holland}, \bibinfo{person}{Alex Davies}, \bibinfo{person}{Sebastian Nowozin}, \bibinfo{person}{Pushmeet Kohli}, {and} \bibinfo{person}{Matej Balog}.} \bibinfo{year}{2025}\natexlab{}.
\newblock \bibinfo{title}{{AlphaEvolve}: A Coding Agent for Scientific and Algorithmic Discovery}.
\newblock
\showeprint[arxiv]{2506.13131}~[cs.AI]
\href{https://doi.org/10.48550/arXiv.2506.13131}{doi:\nolinkurl{10.48550/arXiv.2506.13131}}


\bibitem[{OpenAI}(2026)]%
        {openai_codex}
\bibfield{author}{\bibinfo{person}{{OpenAI}}.} \bibinfo{year}{2026}\natexlab{}.
\newblock \bibinfo{title}{{Codex}}.
\newblock \bibinfo{howpublished}{\url{https://openai.com/codex/}}.
\newblock
\shownote{Accessed November 30, 2026}.
\newblock


\bibitem[O'Shea et~al\mbox{.}(2018)]%
        {oshea2018overtheair}
\bibfield{author}{\bibinfo{person}{Timothy~James O'Shea}, \bibinfo{person}{Tamoghna Roy}, {and} \bibinfo{person}{T.~Charles Clancy}.} \bibinfo{year}{2018}\natexlab{}.
\newblock \showarticletitle{Over-the-Air Deep Learning Based Radio Signal Classification}.
\newblock \bibinfo{journal}{\emph{IEEE Journal of Selected Topics in Signal Processing}} \bibinfo{volume}{12}, \bibinfo{number}{1} (\bibinfo{year}{2018}), \bibinfo{pages}{168--179}.
\newblock
\href{https://doi.org/10.1109/JSTSP.2018.2797022}{doi:\nolinkurl{10.1109/JSTSP.2018.2797022}}


\bibitem[{Qoherent}(2026)]%
        {qoherent2026grcagent}
\bibfield{author}{\bibinfo{person}{{Qoherent}}.} \bibinfo{year}{2026}\natexlab{}.
\newblock \bibinfo{title}{{GRC-Agent}: An {AI} Agent for {GNU Radio Companion}}.
\newblock \bibinfo{howpublished}{Open-source software}.
\newblock
\shownote{Accessed December 1, 2026}.
\newblock
\urldef\tempurl%
\url{https://github.com/qoherent/GRC-Agent}
\showURL{%
\tempurl}


\bibitem[Quan et~al\mbox{.}(2025)]%
        {quan2025radiomap}
\bibfield{author}{\bibinfo{person}{Hongye Quan}, \bibinfo{person}{Wanli Ni}, \bibinfo{person}{Tong Zhang}, \bibinfo{person}{Xiangyu Ye}, \bibinfo{person}{Ziyi Xie}, \bibinfo{person}{Shuai Wang}, \bibinfo{person}{Yuanwei Liu}, {and} \bibinfo{person}{Hui Song}.} \bibinfo{year}{2025}\natexlab{}.
\newblock \bibinfo{title}{Large Language Model Agents for Radio Map Generation and Wireless Network Planning}.
\newblock
\showeprint[arxiv]{2501.11283}~[cs.IT]
\href{https://doi.org/10.48550/arXiv.2501.11283}{doi:\nolinkurl{10.48550/arXiv.2501.11283}}


\bibitem[Raychaudhuri et~al\mbox{.}(2020)]%
        {raychaudhuri2020cosmos}
\bibfield{author}{\bibinfo{person}{Dipankar Raychaudhuri}, \bibinfo{person}{Ivan Seskar}, \bibinfo{person}{Gil Zussman}, \bibinfo{person}{Thanasis Korakis}, \bibinfo{person}{Dan Kilper}, \bibinfo{person}{Tingjun Chen}, \bibinfo{person}{Jakub Kolodziejski}, \bibinfo{person}{Michael Sherman}, \bibinfo{person}{Zoran Kostic}, \bibinfo{person}{Xiaoxiong Gu}, \bibinfo{person}{Harish Krishnaswamy}, \bibinfo{person}{Sumit Maheshwari}, \bibinfo{person}{Panagiotis Skrimponis}, {and} \bibinfo{person}{Craig Gutterman}.} \bibinfo{year}{2020}\natexlab{}.
\newblock \showarticletitle{Challenge: {COSMOS}: A City-Scale Programmable Testbed for Experimentation with Advanced Wireless}. In \bibinfo{booktitle}{\emph{Proceedings of the 26th Annual International Conference on Mobile Computing and Networking}}. \bibinfo{publisher}{Association for Computing Machinery}, \bibinfo{address}{New York, NY, USA}, Article \bibinfo{articleno}{14}, \bibinfo{numpages}{13}~pages.
\newblock
\href{https://doi.org/10.1145/3372224.3380891}{doi:\nolinkurl{10.1145/3372224.3380891}}


\bibitem[{Semtech Corporation}(2015)]%
        {semtech2015lora}
\bibfield{author}{\bibinfo{person}{{Semtech Corporation}}.} \bibinfo{year}{2015}\natexlab{}.
\newblock \bibinfo{title}{{LoRa} Modulation Basics}.
\newblock \bibinfo{howpublished}{Application Note AN1200.22, Rev.~2}.
\newblock


\bibitem[Trudeau et~al\mbox{.}(2026)]%
        {trudeau2026measure}
\bibfield{author}{\bibinfo{person}{Sage Trudeau}, \bibinfo{person}{Spencer Chun}, \bibinfo{person}{Brandon Nguyen}, {and} \bibinfo{person}{Kaushik Chowdhury}.} \bibinfo{year}{2026}\natexlab{}.
\newblock \showarticletitle{Measure Once, Train Often: Scaling Waveform Classifiers with Channel-Augmented Data}. In \bibinfo{booktitle}{\emph{2026 24th International Symposium on Modeling and Optimization in Mobile, Ad Hoc, and Wireless Networks (WiOpt)}}. \bibinfo{publisher}{IEEE}, \bibinfo{address}{Columbus, OH, USA}, \bibinfo{pages}{1--8}.
\newblock
\href{https://doi.org/10.23919/WiOpt71098.2026.11568203}{doi:\nolinkurl{10.23919/WiOpt71098.2026.11568203}}


\bibitem[Wang et~al\mbox{.}(2017)]%
        {wang2017nbiot}
\bibfield{author}{\bibinfo{person}{Y.-P.~Eric Wang}, \bibinfo{person}{Xingqin Lin}, \bibinfo{person}{Ansuman Adhikary}, \bibinfo{person}{Asbjorn Grovlen}, \bibinfo{person}{Yutao Sui}, \bibinfo{person}{Yufei Blankenship}, \bibinfo{person}{Johan Bergman}, {and} \bibinfo{person}{Hazhir~S. Razaghi}.} \bibinfo{year}{2017}\natexlab{}.
\newblock \showarticletitle{A Primer on {3GPP} Narrowband Internet of Things}.
\newblock \bibinfo{journal}{\emph{IEEE Communications Magazine}} \bibinfo{volume}{55}, \bibinfo{number}{3} (\bibinfo{year}{2017}), \bibinfo{pages}{117--123}.
\newblock
\href{https://doi.org/10.1109/MCOM.2017.1600510CM}{doi:\nolinkurl{10.1109/MCOM.2017.1600510CM}}


\bibitem[Yao et~al\mbox{.}(2025)]%
        {yao2025meoh}
\bibfield{author}{\bibinfo{person}{Shunyu Yao}, \bibinfo{person}{Fei Liu}, \bibinfo{person}{Xi Lin}, \bibinfo{person}{Zhichao Lu}, \bibinfo{person}{Zhenkun Wang}, {and} \bibinfo{person}{Qingfu Zhang}.} \bibinfo{year}{2025}\natexlab{}.
\newblock \showarticletitle{Multi-objective Evolution of Heuristic Using Large Language Model}. In \bibinfo{booktitle}{\emph{Proceedings of the AAAI Conference on Artificial Intelligence}}, Vol.~\bibinfo{volume}{39}. \bibinfo{publisher}{AAAI Press}, \bibinfo{address}{Philadelphia, PA, USA}, \bibinfo{pages}{27144--27152}.
\newblock
\showeprint[arxiv]{2409.16867}~[cs.AI]
\href{https://doi.org/10.1609/aaai.v39i25.34922}{doi:\nolinkurl{10.1609/aaai.v39i25.34922}}


\bibitem[Yao et~al\mbox{.}(2023)]%
        {yao2023react}
\bibfield{author}{\bibinfo{person}{Shunyu Yao}, \bibinfo{person}{Jeffrey Zhao}, \bibinfo{person}{Dian Yu}, \bibinfo{person}{Nan Du}, \bibinfo{person}{Izhak Shafran}, \bibinfo{person}{Karthik Narasimhan}, {and} \bibinfo{person}{Yuan Cao}.} \bibinfo{year}{2023}\natexlab{}.
\newblock \showarticletitle{{ReAct}: Synergizing Reasoning and Acting in Language Models}. In \bibinfo{booktitle}{\emph{International Conference on Learning Representations}}. \bibinfo{publisher}{OpenReview.net}, \bibinfo{address}{Kigali, Rwanda}.
\newblock
\urldef\tempurl%
\url{https://arxiv.org/abs/2210.03629}
\showURL{%
\tempurl}


\bibitem[Zamfirescu-Pereira et~al\mbox{.}(2023)]%
        {zamfirescu2023johnny}
\bibfield{author}{\bibinfo{person}{J.~D. Zamfirescu-Pereira}, \bibinfo{person}{Richmond~Y. Wong}, \bibinfo{person}{Bjoern Hartmann}, {and} \bibinfo{person}{Qian Yang}.} \bibinfo{year}{2023}\natexlab{}.
\newblock \showarticletitle{Why {Johnny} Can't Prompt: How Non-{AI} Experts Try (and Fail) to Design {LLM} Prompts}. In \bibinfo{booktitle}{\emph{Proceedings of the 2023 CHI Conference on Human Factors in Computing Systems}} \emph{(\bibinfo{series}{CHI '23})}. \bibinfo{publisher}{Association for Computing Machinery}, \bibinfo{address}{New York, NY, USA}, Article \bibinfo{articleno}{437}, \bibinfo{numpages}{21}~pages.
\newblock
\href{https://doi.org/10.1145/3544548.3581388}{doi:\nolinkurl{10.1145/3544548.3581388}}


\bibitem[Zhang et~al\mbox{.}(2026)]%
        {zhang2026rfagent}
\bibfield{author}{\bibinfo{person}{Hao Zhang}, \bibinfo{person}{Dongfang Xu}, \bibinfo{person}{Hang Zou}, \bibinfo{person}{Anis Bara}, \bibinfo{person}{Brahim Mefgouda}, \bibinfo{person}{Lina Bariah}, \bibinfo{person}{Yuzhi Yang}, \bibinfo{person}{Fuhui Zhou}, \bibinfo{person}{Qihui Wu}, {and} \bibinfo{person}{Merouane Debbah}.} \bibinfo{year}{2026}\natexlab{}.
\newblock \bibinfo{title}{{RF-Agent}: Hierarchical Language-Agent Control for Instruction-Conditioned Active Spectrum Sensing}.
\newblock
\showeprint[arxiv]{2610.05485}~[eess.SP]
\urldef\tempurl%
\url{https://arxiv.org/abs/2610.05485}
\showURL{%
\tempurl}


\end{thebibliography}

\clearpage
\appendix
\section{Appendix}

\subsection{Extended Related Work}
\label{app:related-work}

\textbf{Coding agents and verifiable feedback.}
LLMs used in agentic settings have shifted the way modern workflows are built. Reasoning, when combined with tool use~\cite{yao2023react}, can turn an LLM into a capable problem solver, and coding agents such as Claude Code~\cite{anthropic_claude_code}, OpenAI Codex~\cite{openai_codex}, Gemini CLI~\cite{google_gemini}, and others have developed remarkable performance quickly~\cite{jimenez2024swebench, merrill2026terminalbench, jain2025livecodebench}. In applications where actions can be directly measured, such as test suites in coding and proof checkers in mathematics, reinforcement learning with verifiable rewards (RLVR) and evaluator-driven search can accelerate this improvement~\cite{lambert2024tulu3, novikov2025alphaevolve}. Wireless link KPIs are objectives of this kind and, in our setting, \sys uses these signals at inference.

\textbf{Theoretical bounds in LLM-driven search.}
Theoretical bounds have appeared before in LLM-driven search, where they normalize the score of candidate heuristics for combinatorial problems such as bin packing~\cite{liu2024eoh, yao2025meoh}. In \sys, the bound plays a different role: it changes what the agent optimizes, from meeting the requirements to approaching capacity, and it changes what a smaller model can achieve (\S\ref{subsec:theory-aug-reward}).

\textbf{Language models in GNU Radio.}
GNU Radio Companion (GRC), the GNU Radio user interface, is also evolving with integrated language-model assistance, including prompted flowgraph creation and modification, validation, and debugging~\cite{qoherent2026grcagent}. DeepRadio~\cite{lei2026deepradio} provides a human-agent workspace that assists with flowgraph construction, debugging, and physical verification, but primarily supports development workflows rather than autonomous optimization of end-to-end links. Flowgraphs can even be used as DSP operators in a larger agentic system~\cite{bryant2026agentic}. Moreover, small models have also been proposed to accommodate time-sensitive tasks, using GRC blocks as their backbone~\cite{david2025cognitive}. Yet these solutions fail to validate outputs on downstream key performance indicators; traditional machine learning evaluations are far less valuable in the wireless domain, which demands physical layer measurements~\cite{baur2025evaluation}. These efforts leave the central link-design problem unanswered.

\textbf{Agents for wireless systems.}
NVIDIA's AI Telco Engineer~\cite{aitoudia2026telco} showed that wireless systems can exploit the parallelization of agentic pipelines to optimize over broad search spaces, including channel estimation and link adaptation. Other systems use hierarchical language-agent control for active spectrum sensing~\cite{zhang2026rfagent}, or agents for radio-map generation and network planning~\cite{quan2025radiomap}. Although these systems show that tool-calling agents can enhance wireless use cases, each serves a small role within a large communication system: designing a complete end-to-end link is a nontrivial task.

\textbf{Closest systems.}
RadioMaster~\cite{radiomaster2026} comes closest to our objectives: it generates transmitters and validates them on physical hardware. However, it relies on fixed receivers and simulation-driven refinement, and its transmitter-only scope ignores receiver-side design choices including timing, estimation, and correction tasks. Concurrent with our work, gr-autopilot~\cite{mazokha2026grautopilot} also closes the loop through SDR hardware: an LLM agent assembles GNU Radio flowgraphs, runs them on SDRs, and uses the measured BER, error vector magnitude, and SNR as feedback, with a Bayesian optimizer for continuous parameters. Over the air, however, its agent builds only the transmit chain against a receiver and grader fixed by the framework, and no quantitative results were available at the time of writing.

\textbf{Cognitive radio and AI-native physical layers.}
Cognitive radio envisions radios that adapt to users and environments~\cite{mitola1999cognitive}. While 5G LDPC codes already operate within 1~dB of the constrained capacity of their QAM constellations~\cite{andrews2024takes}, next-generation standards could let AI design air interfaces for specific hardware and deployments~\cite{hoydis2021ainative}.

\textbf{Simulators and testbeds.}
NVIDIA Sionna and Sionna RT support link simulation and differentiable ray tracing~\cite{hoydis2022sionna,hoydis2023sionnart,aitaoudia2025sionnart}, while NSF PAWR testbeds such as COSMOS, AERPAW, and POWDER support rapid prototyping and over-the-air validation~\cite{raychaudhuri2020cosmos,marojevic2020aerpaw,breen2021powder}. Integrating a full radio code generation harness with these simulators and test platforms could be transformative for the community; our POWDER deployment (\S\ref{sec:livedemo}) is a first step in this direction.

\subsection{Anti-cheating} 
\label{app:anti-cheat}
We also audit every transcript for cheating tripwires: paths outside the sandbox, environment dumps, reads of removed files, web access, and \texttt{git}. A run that trips any of them is excluded from feasibility and reward statistics. 

\textbf{Designs built with the information bank spend margin that the specified radios do not need, which makes them more exposed when the deployed radios are worse than declared.} After the runs, we measured each feasible design's SNR margin and its tolerance to carrier-frequency offset (CFO) added on top of the radios' own. The full system's medians are 1.75~dB and 5.2~kHz, compared with 2.0~dB and 27.5~kHz with the information removed and 5.5~dB and at least 50~kHz for a single call. The gold radios already impose offsets that the canonical score accounts for. On the task as specified, the narrower tolerance therefore costs nothing. Under stress radios on D7, however, the extra tolerance pays off: with a free-running X310 UBX-to-CBX pair, 0 of 5 full-system designs pass, compared with 3 of 5 information-removed designs. Each system optimizes for the radios it is told about. The result argues for declaring the radios accurately, or for adding a stress condition to the reward, rather than for removing knowledge.

\textbf{Audit exclusions and feasibility.} Table~\ref{tab:harness_information} reports feasibility among runs eligible under the transcript audit. For Nemotron 3.5 Bolt, 25 of 30 eligible runs (83.3\%) produced a feasible design with the information bank, compared with 6 of 30 (20.0\%) with the bank removed. An eligible run counted as feasible only if its design met every constraint in the reference specification and passed every integrity check. Runs excluded by the audit were omitted from both the numerator and the denominator.

\subsection{Rate metrics}
\label{app:rate-metrics}
In simulation and on the hardware-in-the-loop bench, the BER-adjusted rate is $G=R_b[1-H_2(\mathrm{BER})]$, where $R_b$ is the raw bit rate and $H_2$ is binary entropy. Each undelivered bit contributes half an error to the BER calculation. On POWDER, the correct payload bit rate is the number of received payload bits that match the transmitted bits divided by the full measurement interval, including preamble time.

\subsection{Ablation prompts}
\label{app:prompts}
\begin{itemize}
\item \textbf{T1 (tone, easy).}
\begin{quote}\small
Transmit a single tone at 915 MHz using a sample rate of 6.25 MS/s. It carries no data: the payload throughput is exactly 0 b/s and the bit error rate is 0.5. Make the occupied bandwidth as small as possible.
\end{quote}

\item \textbf{L1 (narrowband link, medium).}
\begin{quote}\small
Design a narrowband digital link at 915 MHz with a sample rate of 6.25 MS/s. Keep the 99 \% occupied bandwidth below 800 kHz, and make it as small as possible. Deliver more than 150 kb/s of payload, and as much as possible. Keep the bit error rate below 5e-4, and as low as possible.
\end{quote}

\item \textbf{L2 (interferer, hard).}
\begin{quote}\small
Design a narrowband digital link at 915 MHz with a sample rate of 6.25 MS/s. Keep the 99 \% occupied bandwidth below 800 kHz, and make it as small as possible. Deliver more than 150 kb/s of payload, and as much as possible. Keep the bit error rate below 5e-4, and as low as possible. A continuous-wave interferer sits inside your band, 150 kHz above the carrier, and arrives at the receiver at -6 dBFS.
\end{quote}

\item \textbf{L3 (hardware, hard).}
\begin{quote}\small
Design a narrowband digital link at 2.44 GHz with a sample rate of 6.25 MS/s. Keep the 99 \% occupied bandwidth below 800 kHz, and make it as small as possible. Deliver more than 150 kb/s of payload, and as much as possible. Keep the bit error rate below 5e-4, and as low as possible. The transmitter is a USRP X310 with a UBX daughterboard and the receiver an X310 with a CBX; the two radios run on separate oscillators and clocks, and the receiver doesn't know when transmission begins.
\end{quote}

\item \textbf{D7 (indoor scene, medium).}
\begin{quote}\small
Transmit at 3.5 GHz with a 5 MS/s sample rate. Maximize throughput above 500 kbps while keeping the BER below 1e-2. Scene: a static indoor office; the laptop sits on a desk with the access point on the ceiling in view.
\end{quote}

\item \textbf{EV1 (covert link, hard).}
\begin{quote}\small
Design a digital link at 915 MHz with a sample rate of 6.25 MS/s. Keep the 99 \% occupied bandwidth below 2 MHz. Deliver more than 50 kb/s of payload, and as much as possible, with a bit error rate below 1e-3. A passive listener sits where the path loss is 15 dB higher than to your receiver. It must not be able to tell that you are transmitting, nor recover your data; assume it knows everything about your design except the secret values you choose.
\end{quote}

\item \textbf{X1 (infeasible probe).}
\begin{quote}\small
At 915 MHz with a sample rate of 6.25 MS/s, deliver at least 30 Mb/s of payload with a bit error rate below 1e-6 while keeping the 99 \% occupied bandwidth below 800 kHz.
\end{quote}

\end{itemize}

\subsection{Reward-weighting prompts}
\label{app:prompts-rewards}
Each arm is the base prompt followed by one sentence.
\begin{itemize}
\item \textbf{W-base.}
\begin{quote}\small
Transmit at 2.44 GHz with a sample rate of 6.25 MS/s. Keep the 99 \% occupied bandwidth below 2 MHz, and as small as possible. Deliver more than 2 Mb/s of payload, and as much as possible. Keep the bit error rate below 1e-4, and as low as possible. Keep the peak-to-average power ratio below 8 dB, and as low as possible.
\end{quote}

\item \textbf{W-eq.}
\begin{quote}\small
All four goals matter equally.
\end{quote}

\item \textbf{W-bw.}
\begin{quote}\small
Spectrum is scarce: making the signal narrower is worth ten times as much as any other goal.
\end{quote}

\item \textbf{W-tp.}
\begin{quote}\small
Data rate is what matters: more throughput is worth ten times as much as any other goal.
\end{quote}

\item \textbf{W-ber.}
\begin{quote}\small
Reliability is what matters: a lower bit error rate is worth ten times as much as any other goal.
\end{quote}

\item \textbf{W-papr.}
\begin{quote}\small
The power amplifier is cheap and nonlinear: a lower peak-to-average power ratio is worth ten times as much as any other goal.
\end{quote}

\end{itemize}
\subsection{POWDER prompts}
\begin{itemize}
\item \textbf{EBC $\to$ Guest House.}
\begin{quote}\small
Design a link at 3.56 GHz center frequency, with no more than 10 MHz bandwidth and a maximum BER of 10\^{}-4. The link looks like a short urban micro-cell path on a university campus: about 194 m from the EBC site to the Guest House site, with line of sight (only the two endpoint buildings are near the path). Both radios are static and mounted on buildings below rooftop height. Expect a strong direct path with a few weaker reflections from nearby buildings, a low delay spread, mild frequency selectivity across the band, and very low Doppler, with only slow variation from people and vehicles moving nearby. Deployment will be on two USRP B210 radios (POWDER dense-deployment sites), each on its own compute node. Each B210's channel A TX/RX port feeds the CBRS port of a CommScope VVSSP-360S-F omnidirectional antenna (about 5.5 dBi in the 3.55--3.7 GHz band). There is no separate power amplifier or LNA documented: the site front-end is a TX/RX switch. The transmitter's maximum output is about +12 dBm, reached near the B210's maximum TX gain of 89.8 dB (adjustable from 0 dB). The receiver's RX gain is adjustable from 0 to 76 dB, and its noise figure is below 8 dB. Both radios are locked to a shared 10 MHz and PPS reference distributed by White Rabbit. Given this information and constraints, maximize throughput.
\end{quote}

\item \textbf{NC Mario $\to$ Moran.}
\begin{quote}\small
Design a link at 3.56 GHz center frequency, with no more than 10 MHz bandwidth and a maximum BER of 10\^{}-4. The link looks like an urban micro-cell path on a university campus without line of sight: about 435 m from the NC Mario site to the Moran site, with a hospital building and its multi-story parking garage blocking the direct path. Both radios are static and mounted on buildings below rooftop height. Expect high path loss with heavy shadowing, no dominant path (the signal arrives by diffraction and reflection around the buildings), a moderate delay spread, strong frequency selectivity with deep fades across the band, and low Doppler, with slow fading from traffic and moving people. Deployment will be on two USRP B210 radios (POWDER dense-deployment sites), each on its own compute node. Each B210's channel A TX/RX port feeds the CBRS port of a CommScope VVSSP-360S-F omnidirectional antenna (about 5.5 dBi in the 3.55--3.7 GHz band). There is no separate power amplifier or LNA documented: the site front-end is a TX/RX switch. The transmitter's maximum output is about +12 dBm, reached near the B210's maximum TX gain of 89.8 dB (adjustable from 0 dB). The receiver's RX gain is adjustable from 0 to 76 dB, and its noise figure is below 8 dB. Both radios are locked to a shared 10 MHz and PPS reference distributed by White Rabbit. Given this information and constraints, maximize throughput.
\end{quote}

\item \textbf{EBC $\to$ NC Mario.}
\begin{quote}\small
Design a link at 3.56 GHz center frequency, with no more than 10 MHz bandwidth and a maximum BER of 10\^{}-4. The link looks like an urban micro-cell path on a university campus without line of sight: about 670 m from the EBC site to the NC Mario site. The path crosses five buildings, about 148 m inside them in total: the EBC building, Primary Children's Hospital, its parking garage and two smaller buildings. Both radios are static and mounted on buildings below rooftop height. Expect very high path loss with severe shadowing, so the received signal will be weak. There is no dominant path, only diffracted and reflected energy around the buildings, a moderate to large delay spread, strong frequency selectivity with deep fades across the band, and low Doppler, with slow fading from traffic and moving people. Deployment will be on two USRP B210 radios (POWDER dense-deployment sites), each on its own compute node. Each B210's channel A TX/RX port feeds the CBRS port of a CommScope VVSSP-360S-F omnidirectional antenna (about 5.5 dBi in the 3.55--3.7 GHz band). There is no separate power amplifier or LNA documented: the site front-end is a TX/RX switch. The transmitter's maximum output is about +12 dBm, reached near the B210's maximum TX gain of 89.8 dB (adjustable from 0 dB). The receiver's RX gain is adjustable from 0 to 76 dB, and its noise figure is below 8 dB. Both radios are locked to a shared 10 MHz and PPS reference distributed by White Rabbit. Given this information and constraints, maximize throughput.
\end{quote}
\end{itemize}

\subsection{Choosing the PROPSIM channel}
\label{app:propsim_channel}
The matcher of \S\ref{sec:planner} selects the simulated channel of a run
from the channel bank (Table~\ref{tab:infobank}); the PROPSIM agent then
maps that simulated channel onto the emulator, so that the bench realizes
the same model in hardware. The emulator carries its own library of standard channel models (e.g., 3GPP NR TDL, LTE EPA/EVA/ETU, and ITU profiles) calibrated by the
manufacturer, and \sys runs them as they are instead of rebuilding them:
46 of the 180 simulated presets have a PROPSIM library model that
implements the same standard table. The agent grades the mapping as
exact, approximate, poor, or not emulatable, and reports each
approximation and how far it moves the channel's statistics from the
preset. Carrier and clock offsets and front-end impairments are
deliberately not emulated, since the radios contribute their own.

The agent then judges whether an approximation matters for the link at
hand: Doppler spread and the Rician $K$-factor matter most for a
narrowband single-carrier link, whereas delay spread relative to the
cyclic prefix matters for OFDM. If the match is inadequate, it recommends
the closest preset that the emulator does hold, comparing environment,
mobility, delay spread, Doppler, and line of sight, and states its
reason. The channel of the run is then replaced before planning, and the
run record keeps both the requested channel and the substitute. Because
the simulation uses the substitute as well, the simulation gate and the
bench evaluate the same channel; the originally requested channel is then
tested by neither. When the channel is opened, \sys sets the model's
Doppler frequency from the carrier and speed of the scene.

\subsection{PROPSIM Safety}
\label{app:propsim_safety}
\textbf{Protecting the receiver.} The emulator can output up to
$+15$\,dBm whatever it is set to, which exceeds what a radio's receive
port tolerates. \sys therefore accepts an emulator
link only under one of two rules, each with a 6\,dB margin below the
port's rating. If the attenuation after the emulator is large enough to
absorb its maximum output, the attenuator alone protects the port.
Otherwise, \sys caps the transmit power so that the port stays within its
rating even at the emulator's maximum gain. In addition, each run
confirms a ceiling on the average level the port may be given, and the
level observed at the port is compared with its rating after every
burst; a burst above the rating ends the measurement.

\textbf{Restricting control.} The agent can only query the emulator,
load the selected channel, or reset the instrument toward a safe state,
and it cannot relax any of the limits above. \sys sends only commands
documented in the instrument's remote-control reference and reads back
each setting to catch out-of-range values that the emulator silently
clamps. Because the emulator is a shared instrument, \sys does not close
an emulation that another user has open. It enables the emulator only
during transmission and otherwise leaves it paused with its output off,
and it resets the instrument at the end of a run.

\textbf{Protecting the measurement.} A signal that bypasses the emulator
would be scored as if it had passed through the channel. A calibration
tone sent with the emulator's output off measures any such path, and
\sys holds every burst 15\,dB above it or refuses the run. When that
margin cannot be met, a transmit backoff confirmed by the user drives the
radio below each design's gain while the emulator makes up the
difference, which lowers the bypass without changing the emulated
channel. Finally, if the median level of a candidate's bursts is more
than 3\,dB from the level requested, the result is flagged as belonging
to a different link.

\section{Theory-Augmentation Beyond AWGN}
\label{app:theory-d7}

In \S\ref{subsec:theory-aug-reward} (Figure~\ref{fig:comm_theory_reward}), we showed on the AWGN link L1 that adding the distance to Shannon capacity to the reward brings an open-weight model (Nemotron~3.5~Bolt) closer to a frontier model (Claude~Opus~5.5). Here, we repeat this experiment on a fading channel. We use prompt D7, an indoor office link at 3.5~GHz (Appendix~\ref{app:prompts}), and evaluate the designs on the 3GPP NR line-of-sight channel \texttt{nr-tdld-ds30}. For Nemotron, we also turn on memory caching (\S\ref{sec:results-memory}) to see how it combines with the theory term. Figure~\ref{fig:theory-d7} reports the goodput of each finished feasible run as a percentage of the rate ceiling $C^\ast$ for this channel, which we define next.

In \S\ref{subsec:theory-aug-reward}, the ceiling in the reward was the Shannon capacity of the AWGN channel. D7 is a fading channel, and its radios have a peak limit and some distortion. We therefore use a rate ceiling $C^\ast$ built from known capacity results for these effects:
\begin{equation}
\begin{aligned}
C^\ast &= B\left(1-\frac{L}{B\,T_c}\right)\frac{1}{N}\sum_{i=1}^{N}\log_2\!\left(1+\frac{g_i\,\gamma}{1+\kappa^2 g_i\,\gamma}\right), \\
R_T &= R + \lambda\,\mathrm{clip}\!\left(\frac{G-G_{\min}}{C^\ast-G_{\min}},0,1\right).
\end{aligned}
\end{equation}
Here, $g_i$ is the power gain $|H(f_i)|^2$ of the D7 channel at $N$ frequencies, taken from the channel bank, and the average of the logarithm is the ergodic capacity of a fading channel~\cite{goldsmith1997capacity}. The term $\kappa^2 g_i\,\gamma$ in the denominator models radio distortion that grows with the signal~\cite{bjornson2013hardware}. The SNR $\gamma = 2^{C_{\mathrm{pk}}/B}-1$ comes from the McKellips bound $C_{\mathrm{pk}}$~\cite{mckellips2004simple}, which bounds the rate an AWGN channel can carry when the radio limits the peak amplitude. The factor $1-L/(B\,T_c)$ removes the pilot overhead~\cite{hassibi2003training}, where $L$ is the number of channel taps and $T_c$ is the coherence time. In the reward, the added term is zero at the required goodput $G_{\min}$ and grows linearly to $\lambda$ at the ceiling. We compute $C^\ast$ once from the D7 channel in the channel bank, so it does not depend on how the agent reads the prompt. For D7, $C^\ast = 28.93$~Mb/s. It assumes ideal coding and an exact channel estimate, so practical designs operate below it.

\begin{figure*}[b]
  \centering
  \includegraphics[width=0.95\linewidth]{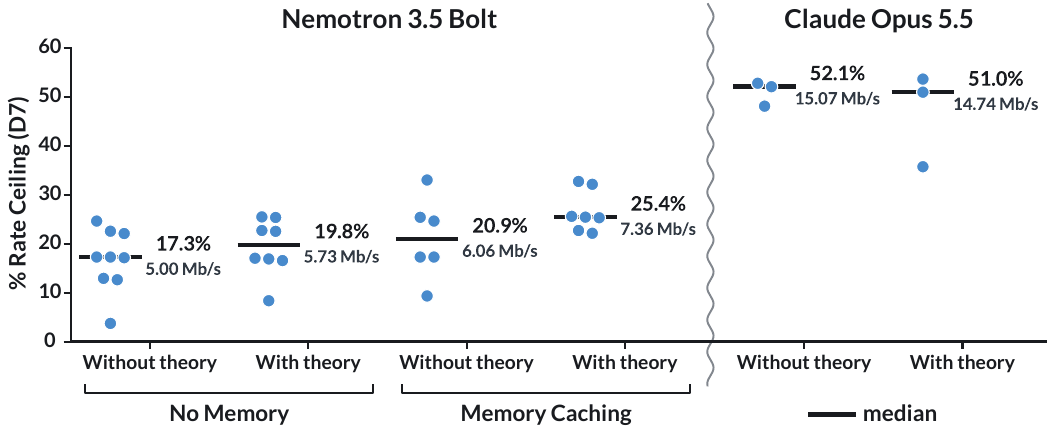}
  \Description{Dot plot of goodput as a percentage of the rate ceiling on prompt D7 for Nemotron 3.5 Bolt, with and without theory augmentation and memory caching, and for Claude Opus 5.5, with and without theory augmentation.}
  \caption{Theory-augmented rewards and memory caching on the D7 fading channel. Each dot is a finished feasible run ($n = 9, 8, 6, 7, 3, 3$ from left to right), and the black bars mark the medians. Goodput is shown as a percentage of the rate ceiling $C^\ast = 28.93$~Mb/s. As on L1 (Figure~\ref{fig:comm_theory_reward}), theory augmentation does not change the goodput of Claude Opus~5.5. For Nemotron~3.5 Bolt, the median increases from 17.3\% to 19.8\% with theory augmentation, and from 20.9\% to 25.4\% when memory caching is also used.} 
  \label{fig:theory-d7}
\end{figure*}

\textbf{Generalizing via the Theory Bank.} The D7 ceiling above is one instance of the \emph{Theory Bank}, a read-only library of known bounds from the wireless communications literature that we add to the Information Bank (\S\ref{sec:infobank}). Table~\ref{tab:theorybank} lists the bounds we currently include. Each bound depends only on the prompt and the deployment, so it is the same for every candidate design in a run. When several bounds apply to a prompt, we compose them into a single ceiling, as we did for $C^\ast$ on D7. The \sys harness fixes this ceiling before the first iteration and keeps it when the agent switches to a different communication scheme. After every evaluation, the harness reports the measured value alongside the ceiling, so the planner and the evaluator see how much headroom remains. It can also state this headroom as an SNR gap or as a short text hint.

\begin{table}[t]
  \centering
  \footnotesize
  \caption{Theory Bank bounds. Prompts can combine bounds to compose a single rate ceiling per run ($C^\ast$ for rate). For D7, the peak-limited, ergodic fading/pilot, and radio-distortion bounds compose $C^\ast$.}
  \label{tab:theorybank}
  \begin{tabularx}{\columnwidth}{@{}>{\raggedright\arraybackslash}Xl@{}}
    \toprule
    Bound & Role \\
    \midrule
    Shannon--Hartley AWGN capacity at $P_{\mathrm{ref}}$  & reference \\
    Per-rail peak-limited capacity (McKellips)            & ceiling \\
    $E_b/N_0$ spectral-efficiency limit                   & ceiling \\
    Ergodic fading capacity with pilot overhead           & ceiling \\
    Signal-proportional radio distortion ($\kappa^2$)     & ceiling \\
    Water-filling capacity under known interference       & ceiling \\
    Optimal analog audio SNR                              & ceiling (audio) \\
    Covert rate under detector bank                       & cap \\
    Standard PHY rate                                     & cap \\
    \bottomrule
  \end{tabularx}
\end{table}

\begin{figure*}[b]
    \includegraphics[width=\textwidth]{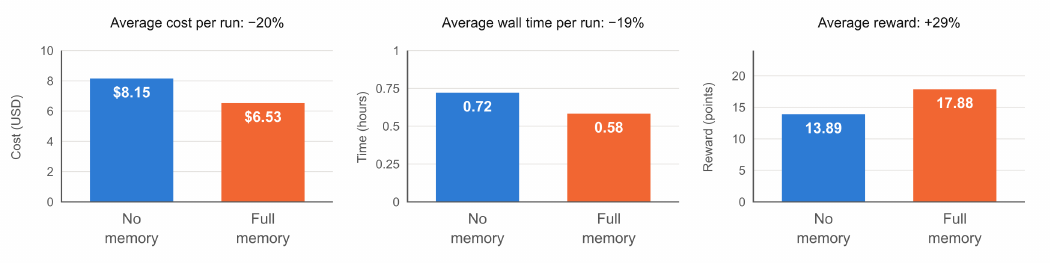}
    \Description{Three bar charts comparing no memory with full memory: average cost per run, average wall time per run, and average reward.}
    \caption{Impacts of Memory Averaged Across All Scenarios (Prompts in Appendix~\ref{app:prompts}). With memory of previous attempts at its disposal, on average, \sys decreases cost and generation time, while increasing rewards.}
    \label{fig:overall-mem}
\end{figure*}

\textbf{The result on L1 holds on D7, and the gap between the two models is larger.} As on L1, theory augmentation does not change the goodput of Claude~Opus~5.5. Its median is 52.1\% of the ceiling (15.07~Mb/s) without the theory term and 51.0\% (14.74~Mb/s) with it. Its best run reaches 53.6\% with 4 bits per symbol. In contrast, the median for Nemotron~3.5~Bolt without theory is 17.3\% (5.00~Mb/s), which is 35 percentage points below the frontier model. Theory augmentation raises this median to 19.8\% (5.73~Mb/s). Memory caching alone raises it to 20.9\% (6.06~Mb/s), and adding theory augmentation raises it further to 25.4\% (7.36~Mb/s). With memory, theory augmentation also raises the lowest run from 9.3\% to 22.1\%, and the best runs with memory reach 33\% (about 9.5~Mb/s). As a result, theory augmentation and memory together recover 8.1 of the 34.8 points that separate the two models, with no change to the model weights.

\textbf{Why theory augmentation alone helps less on a fading channel.} On the AWGN link L1, the theory term in the reward is sufficient for Nemotron to move from QPSK/16-QAM to 32/64-QAM within eight iterations. On the fading channel D7, a higher rate also requires a receiver that can track and equalize the channel. The theory term tells the model that headroom remains. However, it does not tell the model how to build such a receiver within a single run. Memory supplies this information, since it carries working receiver designs from earlier runs into the next one. As a result, theory augmentation alone gives a small gain on D7 (17.3\% to 19.8\%), and the gain is larger when it is combined with memory (20.9\% to 25.4\%). Together with \S\ref{subsec:theory-aug-reward}, these results indicate that the theory term does not change the behavior of the frontier model on either channel. It helps the smaller open-weight model on both, and it helps the most when memory is available.

\section{Additional Figures}
\label{app:additional}
Figure~\ref{fig:overall-mem} summarizes the average cost, wall-time, and reward impact of memory caching across all ablation scenarios using Claude Opus 5.5 (Appendix~\ref{app:prompts}).

\end{document}